%% file: template.tex
\documentclass{article}

\usepackage{arxiv}

\usepackage[utf8]{inputenc} 
\usepackage[T1]{fontenc}    
\usepackage{hyperref}       
\usepackage{url}            
\usepackage{booktabs}       
\usepackage{amsfonts}       
\usepackage{nicefrac}       
\usepackage{microtype}      
\usepackage{lipsum}		
\usepackage{graphicx}
\usepackage{natbib}
\usepackage{doi}
\usepackage{amsthm,amsmath,amssymb}
\usepackage{enumitem}
\usepackage{bm}
\usepackage{aliascnt}
\usepackage[capitalize,noabbrev,nameinlink]{cleveref}

\theoremstyle{plain}
\newtheorem{theorem}{Theorem}[section]

\newaliascnt{proposition}{theorem}
\newtheorem{proposition}[proposition]{Proposition}
\aliascntresetthe{proposition}
\crefname{proposition}{Proposition}{Propositions}

\newaliascnt{lemma}{theorem}
\newtheorem{lemma}[lemma]{Lemma}
\aliascntresetthe{lemma}
\crefname{lemma}{Lemma}{Lemmas}

\newtheorem{corollary}[theorem]{Corollary}

\theoremstyle{definition}
\newtheorem{definition}[theorem]{Definition}

\newaliascnt{assumption}{theorem}

\aliascntresetthe{assumption}
\crefname{assumption}{Assumption}{Assumptions}

\theoremstyle{remark}
\newtheorem{remark}[theorem]{Remark}

\usepackage{mathtools}
\usepackage{dsfont}
\usepackage{siunitx}
\input{macros.tex}

\title{Theoretical Comparison of Independent-Based
Samplers}

\author{François Bertholom \\
	SAMOVAR, Télécom SudParis\\
	\texttt{francois.bertholom@telecom-sudparis.eu} \\
	\And
	Randal Douc \\
	SAMOVAR, Télécom SudParis\\
	\texttt{randal.douc@telecom-sudparis.eu} \\
	\AND
	   François Roueff \\
	LTCI, Télécom Paris \\
	\texttt{francois.roueff@telecom-paris.fr} \\
}

\renewcommand{\headeright}{}
\renewcommand{\undertitle}{}

\hypersetup{
pdftitle={TheoreticalComparisonOfIndependentBasedSamplers},
pdfauthor={François Bertholom,Randal Douc,François Roueff},
}

\begin{document}
\maketitle

\begin{abstract}
	In this work, we analyze the convergence properties of four independent-based Markov Chain Monte-Carlo samplers, the Importance Markov Chain and three algorithms based on multiple tries. We prove that the Multiple-Try Metropolis with Independent Sampling dominates Multiple-Try Metropolis with Independent Balancing and Iterated Sampling Importance Resampling in the Peskun sense, guaranteeing its theoretical superiority over these alternatives. Furthermore, we derive a general formula for obtaining exact uniform convergence rates of these algorithms, assuming that the density ratio between the target and the proposal is bounded. In the unbounded case, while none of the three algorithms based on multiple tries are geometrically ergodic, the Importance Markov Chain only requires a simple exponential moment condition to be geometrically ergodic, or a polynomial moment condition to ensure polynomial ergodicity.
\end{abstract}

\keywords{Markov Chain Monte-Carlo \and Independent Sampling \and Multiple-Try Metropolis \and ISIR \and Importance Markov Chain \and Ergodicity \and Peskun Ordering \and Spectral Gap}

\section{Introduction}

The task of sampling from a complex target probability distribution $\pi$ is a core challenge in modern statistics and machine learning, particularly in Bayesian inference. To obtain samples from the target, it is common to rely on a proposal distribution $q$ which we can simulate from, and correct for the discrepancy between the two using Markov Chain Monte-Carlo (MCMC) methods. While a rich variety of algorithms has been developed to perform this specific task, assessing and comparing their effectiveness is challenging. Moreover, their success depends largely on the quality of the proposals. Most MCMC methods are designed to allow the proposal distributions to be dependent on the state. However, even with this kind of flexibility, constructing a distribution that properly captures the target geometry is often non-trivial. On the other hand, methods such as Variational Inference offer ways to directly obtain a tractable approximation of $\pi$. In this context, the proposals are drawn independently of the current state of the chain, hence we turn to independent-based samplers. Within this family, strategies that utilize multiple proposals at each step \citep{liu2000multiple} have gained significant traction in the community. Intuitively, proposing $k$ candidates and selecting the best one according to their importance weights should accelerate convergence and improve mixing. However, while various configurations have been explored individually, a comprehensive framework comparing their structural advantages remains incomplete. In this work, we aim to contribute to this ongoing effort by providing a rigorous, comparative analysis.

In this paper, we establish a hierarchy among three of these algorithms. To do so, we employ the Peskun ordering, a powerful partial order relation on Markov kernels. Our first contribution is to prove that the Multiple-Try Metropolis with Independent Sampling (MIS), introduced by \cite{yang2023convergence}, dominates both the independent version of the original Multiple-Try Metropolis algorithm \citep{liu2000multiple} and the Iterated Sampling Importance Resampling (ISIR) algorithm \citep{andrieu2010particle} in the Peskun sense. Beyond structural ordering, we seek to quantify exactly how fast these algorithms converge. Generalizing a proof scheme by \cite{wang2022exact}, we derive a general formula for the exact uniform convergence rates of a wide class of independent-based samplers. This allows us to recover the rate established by \cite{yang2023convergence} for the MIS algorithm, and obtain novel results for the other two algorithms.

However, these multiple-try schemes share fundamental limitations. The MIS algorithm, while being the most efficient among the schemes we consider, still converges more slowly than a simple $k$-thinned Independent Metropolis-Hastings chain. More critically, the convergence of these algorithms is heavily tied to the behavior of the importance weights. Unless the density ratio $\pi/q$ is bounded, a regime that is often unrealistic, these chains are never geometrically ergodic. This motivates the examination of a robust alternative: the Importance Markov Chain, introduced by \cite{andral2024importance}. Unlike the multiple-try methods which select a single candidate from a batch, the Importance Markov Chain constructs a Markov chain on an extended space. If the proposals are independent, we refer to this algorithm as the Independent Importance Markov Chain (IIMC). In the bounded case, it recovers the exact rejection sampling mechanism, producing independent samples from $\pi$ itself. Crucially, the IIMC maintains geometric ergodicity in the unbounded regime, provided the importance weights satisfy a simple exponential moment condition. Furthermore, under a milder polynomial moment condition, we are able to guarantee polynomial ergodicity.

The paper is organized as follows. \Cref{sec:framework} introduces the framework, the algorithms, and the main theoretical results. \Cref{sec:tools} details the tools used for comparing two Markov kernels, introducing the notion of Peskun ordering from spectral analysis. In \Cref{sec:proofs}, we prove our main theoretical results, including the ordering theorems, the derivation of exact rates, and the ergodic properties of the IIMC. Finally, \Cref{sec:experiments} provides numerical illustrations supporting our theoretical findings.

\section{Framework and Main Contributions}\label{sec:framework}

We start by introducing the framework and notation that will be used throughout the paper. Then, we define the four algorithms considered in this study. The first three algorithms are based on a multiple-try scheme, while the fourth intuitively interpolates between rejection sampling and importance sampling.
Lastly, we state our main results.

\subsection{General setting}\label{sec:setting}

Let $(\sX, \mX)$ be a measurable space equipped with a $\sigma$-finite
and diffuse reference measure $\zeta$, and let $\mathbb{M}_1(\sX, \mX)$
denote the set of probability measures on $(\sX, \mX)$. We aim to sample from a target
$\pi\in\mathbb{M}_1(\sX, \mX)$ that admits a density with respect to (w.r.t.) $\zeta$. We assume that this
density is only known up to a normalizing constant $Z_{\pi}$. For all
$x\in\sX$,
\begin{equation}\label{eq:pi-normalized}
	\pi(\d x)=\frac{\tilde\pi(x)}{Z_{\pi}}\,\zeta(\d x),
\end{equation}
where $ \tilde\pi(x)$ is explicitly computable for any $ x\in \sX$.
By a standard abuse of notation, $\pi$ denotes either the distribution or its density depending on the context, i.e., $\pi(A)=\int\one_A(x)\pi(x)\zeta(\d x)$ for all $A\in\mX$.
We assume access to a proposal distribution that admits a density $q$ with respect to $\zeta$, from which we can generate independent samples and such that $\pi(\setdef{x\in\sX}{q(x)=0})=0$. We assume that $q$ is computable up to a normalizing constant $Z_q$, i.e.,
\[q(\d x)=\frac{\tilde q(x)}{Z_q}\zeta(\d x),\]
where $\tilde q$ can be evaluated numerically. The relationship between the target $\pi$ and the proposal $q$ is further characterized by the importance weight function $r$ and its unnormalized but computable version $w$, respectively defined for all $x\in\sX$ by
\begin{equation}\label{eq:importance-ratio}
    r(x)=\frac{\pi(x)}{q(x)} \quad \text{and} \quad w(x)=\frac{\tpi(x)}{\tilde q(x)}.
\end{equation}
Above, we use the convention $r(x)=w(x)=0$ for all $x$ such that $q(x)=0$.
While the true density ratio is $r=w\cdot Z_q/Z_{\pi}$, the algorithms discussed in this work rely on ratios of weights, making the knowledge of $Z_{\pi}$ and $Z_q$ unnecessary.
The behavior and convergence properties of the algorithms studied in this paper are tightly linked to the quantity
\[r^{\star} = \piesssup_{x\in\sX}~r(x).\]
In practical cases, specifically when the tails of the proposal are lighter than those of the target, the ratio function $w$ is unbounded and $r^{\star}=\infty$.

\subsection{Algorithms}\label{sec:algorithms}

In this section, we formalize the MCMC frameworks under consideration. The first three algorithms are based on the Multiple-Try principle \citep{liu2000multiple} to construct a Markov chain admitting $\pi$ as its unique invariant distribution. These methods generate a set of independent proposals from $q$, and select one of these candidates for acceptance. In contrast, the fourth algorithm is constructed on an augmented state space, and the study of its convergence properties will necessitate different tools. In what follows, we assume that $k\in\MN^*$ is an integer hyperparameter that defines the number of trials. We adopt the standard convention that empty sums vanish and empty products equal $1$.

\subsubsection{Multiple-Try Metropolis with Independent Balancing}\label{sec:algorithm-mtm}

The Multiple-Try Metropolis with Independent Balancing (MIB) algorithm is a special case of the general Multiple-Try Metropolis framework proposed by \cite{liu2000multiple}, which fits the setting of \Cref{sec:setting}. Given that for some $\ell\in\MN$, we are at $X_{\ell}=x$, the transition mechanism to $X_{\ell+1}$ is defined as follows.
\begin{enumerate}
    \item \textit{Proposals.} Sample $k$ candidates independently from $q$ and call $(y_1, \dots, y_k)$ the outcome.
    \item \textit{Selection.} Select $J\in\{1, \dots, k\}$ with probabilities proportional to the weights $w(y_m)$ defined in \eqref{eq:importance-ratio}, for $m\in\{1, \dots, k\}$.
    \item \textit{Balancing Trials.} Draw $k-1$ new independent samples from $q$ and call $(y_1^*, \dots, y_{k-1}^*)$ the outcome. Set $y_k^*=x$.
    \item \textit{Acceptance.} Set $X_{\ell+1}=y_J$ with probability \begin{equation}
	\alpha_{\MIB}(y_{1:k}, y^*_{1:k}) = \min\left\{1, \frac{\sum_{m=1}^k w(y_m)}{\sum_{m=1}^k w(y_m^*)} \right\}.
	\end{equation}
    Otherwise, set $X_{\ell+1}=x$.
\end{enumerate}

The transition kernel of the MIB algorithm is
\begin{equation}\label{eq:mtm-kernel}
	P_{\MIB}(x, \d y) = \gamma_{\MIB}(x)\delta_x(\d y) + E_k(x, y) \,\pi(\d y),
\end{equation}
where $\gamma_{\MIB}(x)=1-\int  E_k(x, y) \,\pi(\d y)$, and for all $y\in\sX$ we define $E_k(x, y)$ as the integral
\begin{equation}\label{eq:ek-def}
  E_k(x, y)=k \int \min\left\{\frac{1}{r(y) + \sum_{m=1}^{k-1} r(y_m)}, \frac{1}{r(x) + \sum_{m=1}^{k-1} r(y_m^*)}\right\}\left(\prod_{m=1}^{k-1}q(\d y_m)\right)\left(\prod_{m=1}^{k-1}q(\d y_m^*)\right).
\end{equation}
A detailed proof of the kernel expression \eqref{eq:mtm-kernel} is provided in \Cref{app:kernel-mtm}.

\subsubsection{Multiple-Try Metropolis with Independent Sampling}\label{sec:algorithm-MIS}

Multiple-Try Metropolis with Independent Sampling (MIS) draws inspiration from the design of the original Multiple-Try Metropolis algorithm, relying on the idea of simultaneously drawing multiple proposals. Note that in the MIB algorithm, the detailed balance condition is still satisfied if we replace the balancing trials $(y_m^*)_{1\leq m\leq k-1}$ with the samples $(y_m)_{1\leq m \leq k-1}$, and keeping $y_k^*=x$. 
Indeed, because the proposal is independent of the state, the distribution of the auxiliary variable required for the backward move is still $q$. \cite{yang2023convergence} propose this modification, meaning that given a current state $X_{\ell}=x$, the algorithm finds $X_{\ell+1}$ by performing the following steps.
\begin{enumerate}
    \item \textit{Proposals.} Sample independently $y_1, \dots, y_k$ from $q$.
    \item \textit{Selection.} Select $J\in\{1, \dots, k\}$ with probabilities proportional to $w(y_m)$ for $m\in\{1, \dots, k\}$.
    \item \textit{Acceptance.} Set $X_{\ell+1}=y_J$ with probability \[\alpha_{\MTMIS}(x, y_{1:k}, J) = \min\left\{1, \frac{\sum_{m=1}^k w(y_m)}{w(x)-w(y_J)+\sum_{m=1}^k w(y_m)} \right\}.\]
    Otherwise, set $X_{\ell+1}=x$.
\end{enumerate}
We derive the full kernel expression in \Cref{app:kernel-MIS}, in a similar fashion to \cite{yang2023convergence}. The resulting expression is based on the function $H_k$, defined for $z\in\R_+$ by
\begin{equation}\label{eq:hk-def}
  H_k(z)=k \int \frac{1}{z+\sum_{m=1}^{k-1}r(y_m)}\left(\prod_{m=1}^{k-1}q(\d y_m)\right).
\end{equation}
The kernel of the Multiple-Try with Independent Sampling algorithm writes
\begin{equation}\label{eq:MIS-kernel}
    P_{\MTMIS}(x, \d y)=\gamma_{\MTMIS}(x)\delta_x(\d y) + \min\{H_k(r(x)), H_k(r(y))\}\,\pi(\d y).
\end{equation}
where $\gamma_{\MTMIS}(x)=1-\int H_k(\max\{r(x), r(y)\}) \,\pi(\d y)$. Equivalently, since $H_k$ is a decreasing function,
\begin{equation}\label{eq:MIS-kernel-2}
  P_{\MTMIS}(x, \d y)=\gamma_{\MTMIS}(x)\delta_x(\d y) + H_k(\max\{r(x), r(y)\})\,\pi(\d y).
\end{equation}
It is this specific form that allows us to easily compare $P_{\MTMIS}$ to the other kernels considered here.

\subsubsection{Iterated Sampling Importance Resampling}\label{sec:algorithm-isir}

The Iterated Sampling Importance Resampling (ISIR) algorithm is an MCMC transition kernel that extends the classical Sampling/Importance Resampling mechanism of \cite{rubin1987calculation} into an iterative framework, building on the idea of multiple-try kernels \citep{liu2000multiple}. The pooling mechanism, where the current state is included in a set of new independent proposals and selected randomly with probability proportional to the importance weights, was introduced as a special case of the Particle MCMC framework by \cite{andrieu2010particle}. In recent machine learning literature, this specific single-step kernel has been deployed and studied under the ISIR acronym to tackle modern machine learning problems \citep{cao2024adaptive,ruiz2021unbiased,laitinen2025iterated,samsonov2022local}.

Given the current state $X_{\ell}=x$, one iteration can be described as follows.
\begin{enumerate}
    \item \textit{Proposals.} Set $y_0=x$ and sample independently $y_1, \dots, y_k$ from $q$.
    \item \textit{Selection.} Select $J\in\{0, \dots, k\}$ with probabilities proportional to $w(y_m)$ for $m\in\{0, \dots, k\}$.
    \item \textit{Update.} Set $X_{\ell+1}=y_J$.
\end{enumerate}
In \Cref{app:kernel-isir}, we show that the transition kernel for this algorithm writes
\begin{equation}\label{eq:isir-kernel}
  P_{\ISIR}(x, \d y) = \gamma_{\ISIR}(x)\delta_x(\d y) + H_k(r(x)+r(y))\,\pi(\d y),
\end{equation}
where $\gamma_{\ISIR}(x) = 1 - \int H_k(r(x)+r(y))\,\pi(\d y)$, and $H_k$ is defined in \eqref{eq:hk-def}.

\subsubsection{Independent Importance Markov Chain}\label{sec:algorithm-imc}

Unlike the previous algorithms, the IIMC \citep{andral2024importance} does not specify a fixed number of multiple tries, but introduces an extended Markov chain valued in an augmented state space. The analoguous of the tunable integer hyperparameter $k$ is a positive real number $\eta$, which defines a scaled weight function:
\begin{equation}\label{eq:w-kappa}
  w_\eta(x) = \eta\,\frac{\pi(x)}{q(x)}.
\end{equation}
With the notation introduced in \eqref{eq:importance-ratio}, we have
$r=w_1$ and the function $w$ is obtained by setting
$\eta=Z_{\pi}/Z_q$. The IIMC creates an extended Markov chain  $(X_{\ell}, M_{\ell})$
on the space $\sX \times\MN$ whose definition relies on a so-called replication kernel $R$ on $\sX\times\mP(\MN)$, chosen
such that
\begin{equation}
  \label{eq:Rcondition}
\sum_{m=0}^{\infty}mR(x, m)=w_{\eta}(x), \quad \text{for all } x\in\sX.  
\end{equation}
In the equation above, as in the remainder of the paper, we use the convention $R(x,m)=R(x,\{m\})$ for notational ease. While any kernel that satisfies this condition is a valid choice for the IIMC, we focus on the so-called variance-minimizing kernel \citep{andral2024importance} defined by \[R(x, m)=(1-\langle w_{\eta}(x)\rangle) \,\delta_{\lfloor w_{\eta}(x)\rfloor}(\{m\}) + \langle w_{\eta}(x)\rangle\, \delta_{\lfloor w_{\eta}(x)\rfloor + 1}(\{m\}).\]
Above, $\lfloor w_{\eta}(y)\rfloor$ and $\langle w_{\eta}(x)\rangle$ respectively denote the integer and fractional parts of $w_{\eta}(x)$.
The extended Markov chain moves from the state $(X_{\ell}, M_{\ell})=(x, m)$ to $(X_{\ell+1}, M_{\ell+1})$ through the following rules.
\begin{enumerate}
    \item \textit{Deterministic Decay:} If $m \geq 1$, set $(X_{\ell+1}, M_{\ell+1}) = (x, m - 1)$.
    \item \textit{Renewal:} If $m = 0$, let $K=0$ and perform the following loop:
    \begin{enumerate}
        \item While $K=0$:
        \begin{itemize}
            \item Draw a proposal $y \sim q(\cdot)$.
            \item Draw a number of replicas $K \sim R(y, \cdot)$.
        \end{itemize}
        \item Set $(X_{\ell+1}, M_{\ell+1}) = (y, K - 1)$.
    \end{enumerate}
\end{enumerate}

The hyperparameter $\eta$ scales the expected number of replicas generated for each proposal. Indeed, the function $w_{\eta}(x)$ determines the expected number of copies of a state $x$. For an instrumental chain of length $N$, meaning that we draw $N$ proposals from $q$, the expected length of the final IMC chain is $\eta N$. Moreover, the scaling hyperparameter $\eta$ allows the algorithm to function without knowing the normalization constants of the target and proposal distributions. Lastly, the choice of $\eta$ also affects the asymptotic variance of the estimator and the efficiency of the sampler. There is a theoretically optimal $\eta$ that minimizes an upper bound of the variance; see \cite[Theorem 6]{andral2024importance}, and increasing $\eta$ improves the effective sample size, eventually matching that of importance sampling. Increasing $\eta$ beyond a certain point only increases the length of the chain and not the sampling performance.

\subsection{Main Results}\label{sec:main-results}

In this section, we state the main results obtained in this paper. We start with an ordering theorem in \Cref{sec:main-ordering}, which also includes an interesting lemma relevant to its proof. Then, in \Cref{sec:ergodicity}, we provide various results. First, we give a general formula to establish exact rates yielding uniform ergodicity for a wide class of algorithms. We apply this result to derive exact rates for the three algorithms introduced in \Cref{sec:algorithm-mtm,sec:algorithm-MIS,sec:algorithm-isir}, assuming $r^{\star}<\infty$. We then consider the case $r^{\star}=\infty$, which is the most common practical situation. In this case, the first three algorithms are no longer geometrically ergodic. In contrast, we show that an exponential moment condition on the weights is sufficient for the IIMC to be geometrically ergodic. Moreover, a milder polynomial moment condition ensures its polynomial ergodicity.

\subsubsection{Structural Ordering}\label{sec:main-ordering}

We start by defining the notion of Peskun ordering, introduced by \cite{peskun1973optimum}.
\begin{definition}[Peskun Ordering]\label{def:peskun-ordering}
    Let $P_1$ and $P_2$ be two Markov kernels on $\sX\times\mX$ that both admit $\pi$ as their unique invariant distribution. We say that $P_1$ dominates $P_2$ in the Peskun sense if for $\pi$-almost all $x\in\sX$ and all measurable sets $A \in \mX$, we have
\begin{equation}
  P_1(x, A\setminus\{x\}) \geq P_2(x, A\setminus\{x\}).
\end{equation}
\end{definition}
When a kernel is dominant in the Peskun sense, it has better convergence properties. Rigorous definitions and explanations of the fundamental reasons that make a Peskun-dominant kernel more efficient are provided in \Cref{sec:ordering}. The following theorem constitutes the main result on the structural ordering of kernels based on multiple tries and independent proposals.

\begin{theorem}\label{thm:ordering}
    Recall the definitions of the kernels $P_{\MTMIS}$ from \Cref{sec:algorithm-MIS}, given in \eqref{eq:MIS-kernel}; $P_{\ISIR}$ from \Cref{sec:algorithm-isir}, given in \eqref{eq:isir-kernel}; and $P_{\MIB}$ from \Cref{sec:algorithm-mtm}, given in \eqref{eq:mtm-kernel}. In the Peskun sense,
    \begin{enumerate}[label=$(\roman*)$]
        \item The kernel $P_{\MTMIS}$ dominates $P_{\MIB}$.
        \item The kernel $P_{\MTMIS}$ dominates $P_{\ISIR}$.
    \end{enumerate}
\end{theorem}
While the second ordering result will be obtained by comparing the expressions of both kernels, the first claim is based on the following pivotal lemma.
\begin{lemma}\label{lem:inequality-lemma}
  Let $(U,V)$ be an exchangeable pair of real random variables, meaning that the pair $(U, V)$ has the same distribution as $(V, U)$. Let $f$ and $g$ be two comonotonic functions (i.e., for all $u,v\in\R$ we have $(f(u)-f(v))(g(u)-g(v)) \geq 0$). Then, the following inequality holds:
  \[\ME\!\left[\min\{f(U), g(U)\}\right] \geq \ME\!\left[\min\{f(U), g(V)\}\right].\]
\end{lemma}
\begin{proof}
  Consider real numbers $a, a', b, b'$ satisfying the condition $(a-a')(b-b')\geq 0$. We use the notation $a\wedge b=\min(a, b)$. 
  Let us first establish the elementary inequality:
  \begin{equation}\label{eq:elementary-inequality}
    a \wedge b + a' \wedge b' \geq a \wedge b' + a' \wedge b .
  \end{equation}
Let $c=\min\{a, a', b, b'\}$ and note that 
\begin{align*}
	c+\int_c^{\infty} \Big(\one\{u\leq a\}\one\{u\leq b\} + \one\{u\leq a'\}\one\{u\leq b'\}\Big)\,\d u &= a\wedge b + a'\wedge b', \\
	c+\int_c^{\infty} \Big(\one\{u\leq a\}\one\{u\leq b'\} + \one\{u\leq a'\}\one\{u\leq b\}\Big)\,\d u &= a\wedge b' + a\wedge b'.
  \end{align*}
For all $u\in\R$, let $h_u$ be the function defined by $h_u:x\mapsto \one\{u\leq x\}$. This is an non-decreasing function, hence $(h_u(a)-h_u(a'))(h_u(b)-h_u(b'))\geq 0$. By developing this expression and rearranging the terms, we get $h_u(a)h_u(b)+h_u(a')h_u(b')\geq h_u(a)h_u(b')+h_u(a')h_u(b)$. Using this inequality and the previous identities, we obtain \eqref{eq:elementary-inequality}.
  
  Now, let $a = f(U), b = g(U)$ and $a' = f(V), b' = g(V)$. Since $f$ and $g$ are comonotonic, the primary condition $(f(U)-f(V))(g(U)-g(V))\geq 0$ holds everywhere. Applying inequality \eqref{eq:elementary-inequality} pointwise, we obtain:
  \[f(U) \wedge g(U) + f(V) \wedge g(V) \geq f(U) \wedge g(V) + f(V) \wedge g(U).\]
  Taking expectations on both sides yields:
  \[\ME[f(U) \wedge g(U)] + \ME[f(V) \wedge g(V)] \geq \ME[f(U) \wedge g(V)] + \ME[f(V) \wedge g(U)].\]
  Since the pair $(U,V)$ is exchangeable, the inequality simplifies to $2 \ME[f(U) \wedge g(U)] \geq 2 \ME[f(U) \wedge g(V)]$, which concludes the proof.
\end{proof}
\subsubsection{Ergodicity}\label{sec:ergodicity}

\begin{definition}[Geometric and Uniform Ergodicity]\label{def:geometric-ergodicity}
We say that the Markov kernel $P$ is \emph{geometrically ergodic} if there exists a rate $\rho\in(0, 1)$ and $C:\sX\to\R$ such that for $\pi$-almost all $x\in \sX$ and $n\geq1$,
\[\| P^n(x, \cdot) - \pi\| _{\TV} \leq C(x) \rho^n,\]
where $\| \cdot\| _{\TV}$ denotes the Total Variation (TV) distance,
defined by $\| \mu-\nu\| _{\TV}=\sup_{A\in\mX}\sach
\mu(A)-\nu(A)\sach $ for any $\mu,\nu\in\mathbb{M}_1(\sX, \mX)$. When the factor $C(x)$ is bounded uniformly, 
that is, when $\sup_{x \in \sX} C(x) < \infty$, the kernel is called \emph{uniformly ergodic}.
\end{definition}
The following theorem provides a condition based on uniform minorization that guarantees the stronger property of uniform ergodicity. It is a general result that yields exact convergence rates for a wide class of kernels. The proof consists in extending a scheme first proposed by \cite{wang2022exact}, and later applied by \cite{yang2023convergence}.
\begin{theorem}\label{thm:rates}
  Let $P$ be a Markov transition kernel on $(\sX, \mX)$ with stationary distribution $\pi$. Assume the kernel can be written as
  \[P(x, \d y)=\gamma(x)\delta_x(\d y)+(1-\gamma(x))\,T(x, \d y), \quad\text{for all } x\in\sX,\]
  where $\gamma(x)\in [0, 1]$ is the state-dependent holding probability. Let $\gamma^{\star}$ be defined as the essential supremum of the function $\gamma$, i.e., $\gamma^{\star}=\piesssup_{x \in \sX}\gamma(x)$. Assume the following two assertions.
  \begin{enumerate}[label=$(\roman*)$]
    \item $\pi$ is a diffuse measure. \label{item:rates-i}
    \item There exists $\nu\in\mathbb{M}_1(\sX, \mX)$ satisfying the uniform minorization condition\label{item:rates-ii}
  \begin{equation}\label{eq:uniform-minorization}
    (1-\gamma(x))\,T(x, A)\geq(1-\gamma^{\star})\,\nu(A), \quad\text{for all } x\in\sX \text{ and all } A\in\mX.
  \end{equation}
  \end{enumerate}
  Then, the \emph{exact convergence rate} of the chain is $\gamma^{\star}$, and for all $n\in\MN$, we have
  \begin{equation}\label{eq:thm-rate-formula}
  \piesssup_{x\in\sX}\| P^n(x, \cdot)-\pi\| _{\TV}=(\gamma^{\star})^n.
  \end{equation}
  Moreover, for all $\gamma_0<\gamma^\star$, it holds that $\piesssup_{x\in\sX}\sum_{n\geq 1} \gamma_0^{-n} \|P^n(x, \cdot)-\pi\|_{\TV}=\infty$.
\end{theorem}
\begin{remark}
  We say that $\gamma$ is the \emph{holding probability} because if the condition in \ref{item:rates-i} holds, then $T(x, \{x\})=0$ for all $x\in\sX$. Thus, the only way for the chain to remain at $x$ is through the first Dirac term in the kernel.

The \emph{exact convergence rate} is generally defined as \[\limsup_{n\to\infty} \left(\piesssup_{x\in\sX}\| P^n(x, \cdot)-\pi\|_{\TV}\right)^{1/n},\] see, e.g., \cite{yang2023convergence}. In the context of \Cref{thm:rates}, this trivially coincides with $\gamma^\star$ because the sequence inside the $\limsup$ is constant.
\end{remark}
The proof of the theorem is provided in \Cref{sec:formula-rates}.
\begin{remark}
  We prove \eqref{eq:thm-rate-formula} by establishing a lower-bound and a matching upper-bound. Only the first assumption \ref{item:rates-i} is required to obtain $\piesssup_{x\in\sX}\| P^n(x, \cdot)-\pi\| _{\TV}\geq(\gamma^{\star})^n$, while \ref{item:rates-ii} yields $\piesssup_{x\in\sX}\| P^n(x, \cdot)-\pi\| _{\TV}\leq(\gamma^{\star})^n$.
\end{remark}

This allows us to obtain the exact rates for all three algorithms introduced in \Cref{sec:algorithm-mtm,sec:algorithm-MIS,sec:algorithm-isir}.

\begin{proposition}\label{prop:exact-rates}
  Consider the MIB, MIS, and ISIR algorithms defined in \Cref{sec:algorithm-mtm,sec:algorithm-MIS,sec:algorithm-isir}. Assume that $r^{\star}<\infty$. Then all three algorithms are uniformly ergodic, and their exact convergence rates are respectively given by
    \begin{align}
        \rho_{\MIB} &= 1 - k \ME\!\left[\min\left\{\frac{r(Y)}{r(Y) + S_{k-1}}, \frac{r(Y)}{r^{\star} + S_{k-1}^*}\right\}\right], \label{eq:rate-mib}\\
        \rho_{\MTMIS} &= 1 - k \ME\!\left[\frac{1}{r^{\star} + S_{k-1}} \right], \label{eq:rate-mis}\\
        \rho_{\ISIR} &= 1 - k \ME\!\left[\frac{r(Y)}{r^{\star} + r(Y) + S_{k-1}}\right],\label{eq:rate-isir}
    \end{align}
    where $S_{k-1}=\sum_{j=1}^{k-1} r(Y_j)$ and $S_{k-1}^* = \sum_{j=1}^{k-1} r(Y_j^*)$, with $Y, Y_1, \dots, Y_{k-1}, Y_1^*, \dots, Y_{k-1}^*$ a collection of random variables drawn independently from $q$.
\end{proposition}

We prove this proposition at the end of \Cref{sec:formula-rates}.

\begin{remark}
The ordering result in \Cref{thm:ordering} immediately implies that
$\rho_{\MTMIS}\leq\rho_{\MIB}$ and
$\rho_{\MTMIS}\leq\rho_{\ISIR}$.
These inequalities can also be established directly. Indeed, since $Y$ is independent of $S_{k-1}$ and satisfies $\ME[r(Y)]=1$, we may rewrite
$$
\rho_{\MTMIS} = 1-k\ME\!\left[\frac{1}{r^{\star}+S_{k-1}}\right] = 1-k\ME\!\left[\frac{r(Y)}{r^{\star}+S_{k-1}}\right].
$$
This expression can then be compared directly with the corresponding expressions for $\rho_{\MIB}$ and $\rho_{\ISIR}$.
\end{remark}

\Cref{prop:exact-rates} assumes the stringent condition $r^{\star}<\infty$, but in most practical cases we have $r^{\star}=\infty$. Then, we have the following result. 
\begin{proposition}\label{prop:limitations}
If $r^{\star}= \infty$, then none of the kernels $P_{\MIB}$, $P_{\MTMIS}$, and $P_{\ISIR}$ introduced in \Cref{sec:algorithm-mtm,sec:algorithm-MIS,sec:algorithm-isir} are geometrically ergodic.
\end{proposition}
The proof of this result is in \Cref{sec:limitations}. In comparison, the IIMC exhibits more favorable ergodic properties.
\begin{theorem}\label{thm:ergodicity-imc}
    Consider the IIMC algorithm from \Cref{sec:algorithm-imc}.
    \begin{enumerate}[label=$(\roman*)$]
        \item If $\int r(x)^pq(\d x)<\infty$ for some $p>1$, then for any choice of $\eta>0$, the kernel $P_{\IIMC}$ is polynomially ergodic. That is, for some constant $C$ and any initial state $(x, m)\in\sX\times\MN^*$,
        \[\sum_{n=0}^{\infty}(n+1)^{p-1}\|  (P_{\IIMC})^n((x,m),\cdot)-\pi\| _{\TV} \leq C (m+1)^{p}.\]
        \item Assume there exists $\lambda>0$ such that $\int \exp(\lambda r(x))q(\d x)<\infty$. Then, for all $\eta>0$, the kernel $P_{\IIMC}$ is geometrically ergodic.
        \item If $r^{\star}<\infty$ and we choose $\eta<1/r^\star$, then $P_{\IIMC}$ generates a chain $(X_1, 1), \dots, (X_n, 1), \dots$ such that $X_1, \dots, X_n, \dots$ are independent samples from $\pi$. 
    \end{enumerate}
\end{theorem}
We prove this theorem in \Cref{sec:iimc-ergodicity}.

To summarize the main results, the MIS algorithm theoretically outperforms both MIB and ISIR, as it dominates them in the Peskun sense. In the case $r^{\star}<\infty$, we derive exact rates for these three algorithms, recovering the results of \cite{yang2023convergence} for the MIS algorithm, and establishing new results for the other two. However, these algorithms are fundamentally limited, as they can never be geometrically ergodic if $r^{\star}=\infty$. On the other hand, the IIMC is able to sample directly from $\pi$ when $r^{\star}<\infty$. When $r^{\star}=\infty$, simple exponential or polynomial moment conditions are shown to be sufficient to guarantee geometric and polynomial ergodicity, respectively.

\begin{remark}
  A critical limitation of multi-try schemes is their severe performance degradation under unbounded density ratios. \cite{andrieu2018uniform} proved that bounded importance weights are both necessary and sufficient for the uniform ergodicity of ISIR. Under unbounded weights, ISIR degrades to sub-geometric mixing \citep{andrieu2018uniform,laitinen2025iterated}. While \cite{samsonov2022local} recover geometric ergodicity by composing ISIR with local gradient transitions, in this work we are purely interested in the base ISIR setup with independent proposals.
\end{remark}

In the following sections, we recall some well-known facts about the Peskun ordering, explaining how it allows to compare Markov kernels. Then, we prove the results stated above.

\section{Theoretical Tools for Comparing Markov Kernels}\label{sec:tools}

Comparing two MCMC algorithms requires a robust metric for efficiency. While comparing convergence rates can already provide some insight into how efficient given kernels can be, it does not capture the full picture. We turn to the spectral analysis of Markov kernels, which gives precise information about ergodicity and asymptotic variance. In this section, we recall the basic tools for spectral analysis of Markov kernels, and introduce powerful partial order relations.

\begin{remark}
  The tools introduced in this section require the kernels to be positive to be applied properly and meaningfully. In the appendix, we show that the kernels studied in this work are all positive. We prove these results for completeness, as prior works already established them. Specifically, \cite{andrieu2018uniform} proved the reversibility and positivity of the ISIR kernel, while \cite{yang2023convergence} formalized the exact transition kernel for MIS. Recently, \cite{caprio2026analysis} utilized Poincaré inequalities to characterize the spectral gaps of Multiple-Try Metropolis operators.
\end{remark}

\subsection{Uniform Ergodicity and Spectral Analysis}\label{sec:kernels}

Let $P:\sX\times\mX\to[0, 1]$ be a Markov kernel whose unique invariant distribution is $\pi$. Consider equipping the Hilbert space $L^2(\pi) = \setdef{f:\sX\to\MC}{\int |f|^2\, \d\pi < \infty}$ with the inner product $\langle\cdot, \cdot\rangle_{\pi}$ defined for $f, g\in L^2(\pi)$ by $\langle f, g \rangle_{\pi} = \int f(x)g(x)\, \pi(\d x)$, and the induced norm $\| f\|_{\pi} =(\langle f, f \rangle_{\pi})^{1/2}$. We thus identify $P$ with the linear operator $P: L^2(\pi) \to L^2(\pi)$, defined by $Pf(x) = \int f(y)\, P(x, \d y)$. For any $f\in L^2(\pi)$, Jensen's inequality implies $(Pf)^2 \leq P(f^2)$. Integrating this inequality with respect to the invariant measure $\pi$ yields $\|Pf\|_{\pi}^2\leq \|f\|_{\pi}^2$, with equality for $f=\one_{\sX}$. Hence, $P$ is a bounded linear operator with operator norm $\triplenorm{P}=1$. Moreover, since $P$ is $\pi$-invariant, the eigenvalue $1$ has multiplicity $1$ \cite[Proposition 22.1.2]{douc2018markov}. The associated eigenspace corresponds to the set of constant functions. To analyze the convergence properties of $P$, it is standard to restrict the operator to the Hilbert subspace of functions with zero mean,
\[L^2_0(\pi)=\setdef{f\in L^2(\pi)}{\pi(f)=0}.\]
Indeed, since any function $f\in L^2(\pi)$ can be uniquely decomposed as a $f=f_0+C_0$, where $f_0\in L^2_0(\pi)$ and $C_0$ is a constant, the zero-mean component alone encapsulates the information relevant to our study. By $\pi$-invariance, $P$ maps $L^2_0(\pi)$ into itself. We let $P_0$ denote the restriction of $P$ to this subspace and onto itself. The convergence speed of a Markov chain with transition kernel $P$ is governed by the spectral properties of the restricted operator $P_0$. Its spectrum is defined by 
\[\Sp(P_0)=\setdef{\lambda\in\MC}{\lambda\Id-P_0\text{ is not invertible}}.\]
We now assume the additional condition that $P$ is $\pi$-reversible. Then, $P$ is a self-adjoint operator on $L^2(\pi)$ \cite[Lemma 22.1.10]{douc2018markov}. By the Spectral Theorem \cite[Theorem VII.3]{simon1980methods}, the spectrum of $P_0$ is real. Moreover, we know that $\triplenorm{P_0}$ cannot be greater than $1$, hence $\Sp(P_0)\subseteq[-1, 1]$. Define the spectral gap of $P$, denoted by $\Gap(P)$, and its absolute spectral gap, denoted by $\Gap_{\abs}(P)$:
\[\Gap(P)=1-\sup\setdef{\lambda}{\lambda\in \Sp(P_0)} \quad\text{and}\quad\Gap_{\abs}(P)=1-\sup\setdef{\sach \lambda\sach }{\lambda\in \Sp(P_0)}.\]
If $\Gap_{\abs}(P)>0$, then $P$ is geometrically ergodic with the exact convergence rate $\rho=1-\Gap_{\abs}(P)$ \cite[Theorem 22.2.7]{douc2018markov}. The existence of a positive absolute spectral gap also guarantees the finiteness of the asymptotic variance $v(f, P)$ for any $f\in L^2(\pi)$:
\begin{equation}\label{eq:asymptotic-variance}
  v(f, P) = \lim_{N \to \infty} \frac{1}{N}\,\Var_\pi\!\left( \sum_{n=0}^{N-1} f(X_n) \right),
\end{equation}
which appears in Central Limit Theorems such as \cite[Theorem 22.5.5]{douc2018markov}. Minimizing this asymptotic variance is a key objective when designing MCMC samplers.
\begin{remark}
  The existence of a spectral gap in $L^2(\pi)$ alone is not sufficient to guarantee uniform ergodicity. Establishing uniform ergodicity requires a stronger property, namely a spectral gap in $L^\infty(\sX)$. This is typically achieved by proving that the kernel satisfies a uniform minorization condition over the entire state space. In this study, the kernels we study happen to be positive and uniformly ergodic under the assumption of bounded importance weights, therefore the Peskun ordering implies the ordering of asymptotic variances and exact convergence rates.
\end{remark}

\subsection{Orderings of Markov Kernels}\label{sec:ordering}

To compare the efficiency of two $\pi$-reversible Markov kernels, $P_1$ and $P_2$, we rely on specific ordering relations defined on the space of operators.
\begin{definition}[Covariance ordering]
  We say that $P_1$ dominates $P_2$ in the covariance ordering, denoted by $P_1 \succeq P_2$, if for all $f \in L^2_0(\pi)$, we have $\langle P_1 f, f \rangle_\pi \leq \langle P_2 f, f \rangle_\pi$. 
\end{definition}
Intuitively, this implies that the kernel $P_1$ moves ``more orthogonally" on average than $P_2$.
In many cases, verifying the covariance ordering condition directly is not straightforward. A more practical sufficient condition is related to the Peskun ordering introduced in \Cref{def:peskun-ordering}. It is well-known that Peskun ordering implies covariance ordering \citep{tierney1998note}.
Establishing that $P_1 \succeq P_2$ has two major implications for the performance of the MCMC algorithms. First, if $P_1 \succeq P_2$, then for any function $f \in L^2(\pi)$ we have
\[v(f, P_1) \le v(f, P_2).\]
In other words, the dominant kernel yields estimators with better asymptotic variances. Second, covariance ordering implies that the spectral gap of $P_1$ is larger than that of $P_2$, i.e., $\Gap(P_1) \geq \Gap(P_2)$. If the operators $P_1$ and $P_2$ are positive, that is, their spectrums are contained in $[0, 1]$, then the spectral gap coincides with the absolute spectral gap. Consequently, for positive kernels, $P_1 \succeq P_2$ implies
\[\Gap_{\abs}(P_1)\geq\Gap_{\abs}(P_2).\]
If both kernels are uniformly ergodic, the rate of $P_1$ will be smaller than that of $P_2$. The samplers considered in this work are all positive, as shown in \Cref{app:kernel-isir,app:kernel-mtm,app:kernel-MIS}, ensuring that a Peskun-dominant kernel enjoys both a better asymptotic variance and a faster uniform convergence rate.

\section{Theoretical Analysis}\label{sec:proofs}

This section contains the proofs of the statements made in \Cref{sec:main-results}. We start with the proof of \Cref{thm:ordering}, before turning to the ergodic properties given in \Cref{thm:rates} and \Cref{prop:exact-rates}. Then, we demonstrate the limitations of algorithms based on multiple tries. We conclude this section with the proof of \Cref{thm:ergodicity-imc} on the IIMC. As in \Cref{sec:algorithms}, $k$ is a non-zero integer hyperparameter that is related to the number of candidates for each algorithm.

\subsection{Proof of the Ordering Theorem}

We proceed with the proofs of the structural ordering results stated in \Cref{sec:main-ordering}. We establish \Cref{thm:ordering}, which asserts the dominance of the MIS kernel over both the MIB variant and ISIR. \Cref{sec:comparison-MIS-MIB,sec:comparison-MIS-isir} respectively correspond to assertions $(i)$ and $(ii)$ in \Cref{thm:ordering}.

\subsubsection{Peskun Ordering of Multiple-Try Kernels}\label{sec:comparison-MIS-MIB}

We compare the two multiple-try kernels defined in \Cref{sec:algorithm-mtm,sec:algorithm-MIS}. Specifically, we prove that for any $x\in\sX$ and $B\in\mX$ such that $x\notin B$, we have \begin{equation}\label{eq:target-mtmis-mtmib}
P_{\MTMIS}(x, B) \geq P_{\MIB}(x, B).
\end{equation}
By \eqref{eq:mtm-kernel} and \eqref{eq:MIS-kernel}, this will hold if, for any $y\neq x$, we have $H_k(\max\{r(x), r(y)\})\geq E_k(x, y)$. Assume that $Y, Y_1, \dots, Y_{k-1}$ and $Y_1^*, \dots, Y_{k-1}^*$ are independent random variables drawn from $q$. Define the sums $S_{k-1}=\sum_{j=1}^{k-1} r(Y_j)$ and $S_{k-1}^*=\sum_{j=1}^{k-1} r(Y^*_j)$. We have
\begin{align*}
	E_k(x, y)&=k \ME[\min\{(r(y) + S_{k-1})^{-1}, (r(x) + S_{k-1}^*)^{-1}\}], \\
	H_k(\max\{r(x), r(y)\})&=k \ME[\min\{(r(x) + S_{k-1})^{-1}, (r(y) + S_{k-1})^{-1}\}].
\end{align*}
Let $f$ and $g$ be the functions defined on $\R_+$ by $f: s \mapsto 1/(r(y) + s)$ and $g: s \mapsto 1/(r(x) + s)$. Since both functions are decreasing on $\R_+$, they are comonotonic. The random variables $S_{k-1}$ and $S_{k-1}^*$ are sums of independent and identically distributed (i.i.d.) variables, hence they are i.i.d. themselves, which implies that they are exchangeable. We can therefore apply \Cref{lem:inequality-lemma} and get
\begin{equation*}
  \ME[\min\{f(S_{k-1}), g(S_{k-1})\}] \geq \ME[\min\{f(S_{k-1}), g(S_{k-1}^*)\}].
\end{equation*}
Multiplying this inequality by $k$ and integrating with respect to $\pi$ over $B$ yields \eqref{eq:target-mtmis-mtmib}.

\subsubsection{Peskun Ordering of Multiple-Try Metropolis with Independent Sampling and Iterated Sampling Importance Resampling}\label{sec:comparison-MIS-isir}

We now establish that the MIS algorithm dominates ISIR in the Peskun sense. This amounts to showing that for any $x\in\sX$ and any $B\in\mX$ such that $x\notin B$, we have $P_{\ISIR}(x, B) \leq P_{\MTMIS}(x, B)$. By the expressions provided in \eqref{eq:isir-kernel}, we can write
\begin{equation*}
  P_{\ISIR}(x, B) = k \int_{B}\left[\int\frac{\varphi(x, y, y_{1:(k-1)})}{r(y) + \sum_{j=1}^{k-1} r(y_j)} \left(\prod_{j=1}^{k-1} q(\d y_j)\right)\right]\pi(\d y),
\end{equation*}
where we let $\varphi(x, y, y_{1:(k-1)})=(r(y) + \sum_{j=1}^{k-1} r(y_j))/(r(x) + r(y) + \sum_{j=1}^{k-1} r(y_j))$.
In this definition, because $r(y)>0$ for $\pi$-almost every $y\in\sX$, we use the convention $0/0=0$.
Similarly, for the MIS kernel in \eqref{eq:MIS-kernel-2}, we have the expression
\begin{equation*}
  P_{\MTMIS}(x, B)= k \int_{B}\left[\int\frac{\psi(x, y, y_{1:(k-1)})}{r(y) + \sum_{j=1}^{k-1} r(y_j)} \left(\prod_{j=1}^{k-1} q(\d y_j)
  \right)\right]\pi(\d y),
\end{equation*}
where $\psi(x, y, y_{1:(k-1)})=\min\{1, (r(y) + \sum_{j=1}^{k-1} r(y_j))/(r(x) + \sum_{j=1}^{k-1} r(y_j)\}$.
These two expressions of $P_{\MTMIS}$ and $P_{\ISIR}$ make it easy to compare them. The following inequalities are straightforward: $\varphi(x, y, y_{1:(k-1)})\leq 1$ and $\varphi(x, y, y_{1:(k-1)})\leq [r(y) + \sum_{j=1}^{k-1} r(y_j)]/[r(x) + \sum_{j=1}^{k-1} r(y_j)]$. Thus, $\varphi(x, y, y_{1:(k-1)})\leq \psi(x, y, y_{1:(k-1)})$, which implies $P_{\ISIR}(x, B) \leq P_{\MTMIS}(x, B)$. We conclude that the MIS kernel dominates the ISIR kernel for the Peskun ordering.

\begin{remark}
  If the proposed candidate increases the importance weight, i.e, $r(y)\geq r(x)$, then the move is always accepted by MIS since $\psi(x, y, y_{1:(k-1)})=1$ in that case. Because $\varphi(x, y, y_{1:(k-1)})<1$, the same move is not accepted with probability one by ISIR. This observation partially reflects the result of their general comparison.
\end{remark}

\subsection{Ergodicity of Algorithms Based on Multiple Tries}

In this section, we first prove \Cref{thm:rates}, which gives convergence rates in a general setting, assuming a simple uniform minorization condition holds. We then apply this result to the kernels $P_{\MIB}$, $P_{\MTMIS}$, and $P_{\ISIR}$ and derive the rates given in \Cref{prop:exact-rates}. Finally, we address the limitations of these schemes by proving \Cref{prop:limitations}, showing that geometric ergodicity fails 
when importance weights are unbounded. Moreover, we provide a novel proof of the known fact that the uniform convergence rate of MIS is slower than that of $k$-thinned Independent Metropolis-Hastings in \Cref{prop:minor:gamma_mis}.

\subsubsection{A General Formula for Obtaining Geometric Convergence Rates}\label{sec:formula-rates}

We generalize a proof scheme first proposed by \cite{wang2022exact}, and later applied by \cite{yang2023convergence}, to obtain exact convergence rates for specific kernels of the form 
\[P(x, \d y)=\gamma(x)\delta_x(\d y)+(1-\gamma(x))T(x, \d y).\]
The proof relies on establishing both a lower-bound and an upper-bound on the convergence rate. While deriving the lower-bound is quite elementary, obtaining the upper-bound requires using a coupling argument that relies on the famous coupling inequality; see, e.g., \cite[Theorem 19.2.1]{douc2018markov}.

\begin{proof}[Proof of \Cref{thm:rates}]
  We establish the result by proving matching lower and upper bounds.

  \noindent\textit{Lower bound.} Let $x\in\sX$. By definition of the TV distance and \ref{item:rates-i} in the statement of the theorem, for any $n\in\MN^*$ we have 
    \begin{equation}\label{eq:ref-proof-rates}
        \| P^n(x, \cdot)-\pi\| _{\TV}\geq |P^n(x, \{x\})-\pi(\{x\})|=P^n(x, \{x\}).  
    \end{equation}
    Since $P^n(x, \{x\})=\int P^{n-1}(x, \d y)P(y, \{x\})\geq P^{n-1}(x, \{x\})P(x, \{x\})$, a simple induction shows that $P^n(x, \{x\})\geq (P(x, \{x\}))^n\geq \gamma(x)^n$. Plugging this into \eqref{eq:ref-proof-rates} and taking the essential supremum yields
    \[\piesssup_{x\in\sX}\| P^n(x, \cdot)-\pi\| _{\TV}\geq(\gamma^{\star})^n.\]
    Moreover, for $\gamma_0<\gamma^\star$, there exist a set $A$ of non-zero $\pi$-probability such that for all $x\in A$, we have $\gamma(x)\geq\gamma_0$, and therefore $\sum_{n\geq 1} \gamma_0^{-n} \|P^n(x, \cdot)-\pi\|_{\TV}=\infty$.

\noindent\textit{Upper bound.} The upper bound relies on assumption $(ii)$ in the theorem. We start by establishing a mixture representation of the kernel $P$ to facilitate a coupling argument. Let $(x, A)\in\sX\times\mX$ be such that $\gamma(x)\leq\gamma^\star$. The minorization condition in \eqref{eq:uniform-minorization} implies $P(x, A)\geq(1-\gamma(x))T(x, A)\geq(1-\gamma^{\star})\nu(A)$. Therefore, the entire space $\sX$ is a small set and the chain is uniformly ergodic \cite[Theorem 18.2.4]{douc2018markov}. In the remainder of the proof, we use a classical, well-known scheme to derive the rate. 

For $\pi$-almost all $x\in\sX$ and all $A\in\mX$, we have
  \[P(x, A)=(1-\gamma^{\star})\nu(A)+\gamma^{\star}Q(x, A),\]
  where the residual kernel $Q$ is implicitly defined through $P$, $\gamma^{\star}$ and $\nu$.
  We proceed by constructing a maximal coupling of two Markov chains, $(X_n)_{n \ge 0}$ and $(Y_n)_{n \ge 0}$. We define the joint evolution of $(X_{n+1}, Y_{n+1})$ given $(X_{n}, Y_{n}) = (x, y)$ as follows:
  \begin{enumerate}[label=$(\roman*)$]
    \item If $x = y$, draw $X_{n+1} \sim P(x, \cdot)$ and set $Y_{n+1} = X_{n+1}$.
    \item If $x \neq y$,
    \begin{enumerate}
      \item Draw a Bernoulli variable $B_{n+1}$ with mean $1-\gamma^{\star}$.
      \item If $B_{n+1} = 1$. Sample $X_{n+1}\sim\nu$ and set $Y_{n+1}=X_{n+1}$.
      \item If $B_{n+1} = 0$. Sample the next states independently: $(X_{n+1}, Y_{n+1}) \sim Q(x, \cdot)\otimes Q(y, \cdot)$.
    \end{enumerate}
  \end{enumerate}
  Let $\tau$ be the coupling time, defined as the first index $n$ where the chains meet,
  \[\tau=\inf\!\setdef{n\geq 1}{X_n=Y_n}.\]
  This coupling time is smaller than the first time at which the chains meet via regeneration, i.e., when $B_n=1$. Since the Bernoulli trials are independent, for all $n\in\MN^*$ we have
  \[\MP(\tau>n)\leq \prod_{i=1}^{n}\MP(B_i=0)=(\gamma^{\star})^n.\]
  By \cite[Theorem 19.2.1]{douc2018markov}, $\| P^n(x, \cdot)-\pi\|_{\TV}\leq \MP(\tau>n)\leq(\gamma^{\star})^n$ for $\pi$-almost all $x\in\sX$.
  
  Note that \cite[Theorem 19.2.1]{douc2018markov} is stated using
  $V$-norms. The TV norm between two measures $\mu$ and $\nu$, $\|\mu - \nu\|_{\TV} =
  \sup_{A\in\mX} |\mu(A) - \nu(A)|$ corresponds to $\frac12\|\mu
  - \nu\|_V$ with $V=\one_{\sX}$. Since the bound holds for any
  initial state $x\in\sX$ and $\gamma^\star$ does not depends on $x$, taking the essential
  supremum yields the upper bound matching the previous lower bound.
\end{proof}

We can straightforwardly apply \Cref{thm:rates} to the algorithms introduced in \Cref{sec:algorithm-mtm,sec:algorithm-MIS,sec:algorithm-isir} and derive their exact {uniform convergence rates}. We must simply identify the holding probabilities and compute their respective essential suprema.

\begin{proof}[Proof of \Cref{prop:exact-rates}]
  For all three kernels $P_{\MIB}$, $P_{\MTMIS}$, and $P_{\ISIR}$ from \eqref{eq:mtm-kernel}, \eqref{eq:MIS-kernel}, and \eqref{eq:isir-kernel} respectively, we compute the $\pi$-essential supremum of the associated holding probability $\gamma$ and show that it satisfies the uniform minorization condition \eqref{eq:uniform-minorization} in \Cref{thm:rates}. Note that, by definition of the $\pi$-essential supremum, $r$ can take values arbitrarily close to $r^\star$ on any set that has non-zero $\pi$-measure.
  
  We show that $P_{\MTMIS}$ satisfies \eqref{eq:uniform-minorization}
  with $\nu = \pi$ and $\gamma^{\star}=1-H_k(r^{\star})$. For all
  $x\in\sX$, we have
  $\gamma(x)=1-\int H_k(\max\{r(x), r(y)\})\,\pi(\d y)$. It is easy to
  show that $H_k$
  is a continuous, positively valued and decreasing function 
  on $(0,\infty)$. So, by the
  dominated convergence theorem, 
  $z\mapsto \int H_k(\max\{z, r(y)\})\,\pi(\d y)$ is a continuous, positively valued and non-increasing function 
  on $(0,\infty)$. It follows that, by definition of $r^\star$,
  $\piessinf_{x\in\sX}\int H_k(\max\{r(x), r(y)\})\,\pi(\d y)=\int
  H_k(\max\{r^\star, r(y)\})\,\pi(\d y)=H_k(r^\star)$ and
  $\gamma^\star=1-H_k(r^\star)$. Now, let $x\in\sX$. Using the
  notation from \eqref{eq:uniform-minorization}, we have
  $(1-\gamma(x))T(x, \d y)=H_k(\max\{r(x), r(y)\})\,\pi(\d y)\geq
  (1-\gamma^\star)\,\nu(\d y)$, where we set $\nu=\pi$. Hence,
  \Cref{thm:rates} guarantees that $\gamma^\star$, which can be
  expressed as the right-hand side of \eqref{eq:rate-mis}, is the exact
  convergence rate.
  
  We obtain the exact rates for $P_{\MIB}$ and $P_{\ISIR}$ by
  following the same outline: we compute $\gamma^\star$ by monotony
  and continuity, and check that
  \eqref{eq:uniform-minorization} is satisfied with a proper choice of
  $\nu$.

  In the case of $P_{\MIB}$, for all $y\in\sX$ we have
  \[
  \piessinf_{x\in\sX} E_k(x,y)=k \int \min\left\{\frac{1}{r(y) + \sum_{m=1}^{k-1} r(y_m)}, \frac{1}{r^\star+ \sum_{m=1}^{k-1} r(y_m^*)}\right\}\left(\prod_{m=1}^{k-1}q(\d y_m)\right)\left(\prod_{m=1}^{k-1}q(\d y_m^*)\right),
  \]
  and denoting this function of $y$ as $\psi(y)$, we further obtain
\[
1-\gamma(x)=\int E_k(x,y)\;\pi(\d y)\geq \int \psi(y)\;\pi(\d y) =1-\gamma^*\;.
\]
Setting $\nu(\d y)=\psi(y)\pi(\d y)/\int\psi\,\d\pi$, it follows from
the definition of $\psi$ and this computation of $\gamma^*$ that, for all $A\in\mX$ and $\pi$-a.e. $x$,
\[
\int_AE_k(x,y)\;\pi(\d y)\geq (1-\gamma^\star)\,\nu(A)\;, 
\]
which exactly corresponds to  the uniform
minorization condition \eqref{eq:uniform-minorization}. Finally we
observe that replacing $\pi(\d y)$ by $r(y)q(\d y)$ in the
computation of $\gamma^\ast$ above we obtain the expression in the
right-hand side of \eqref{eq:rate-mib}.

  For $P_{\ISIR}$, since $\gamma(x)=1-\int H_k(r(x)+r(y))\,\pi(\d y)$ for all $x\in\sX$, we get the $\pi$-essential supremum $\gamma^\star=1-\int H_k(r^\star+r(y))\,\pi(\d y)$. Moreover, we have the inequality
  \[H_k(r(x)+r(y))\,\pi(\d y)\geq H_k(r^\star+r(y))\,\pi(\d y)=(1-\gamma^\star)\nu(\d y),\]
  where $\nu$ is a probability distribution. This again corresponds to the uniform minorization condition \eqref{eq:uniform-minorization}. We conclude by observing that the previous $\gamma^\star$ can be written as the right-hand side of \eqref{eq:rate-isir}.
\end{proof}

\subsubsection{Limitations of Algorithms Based on Multiple Tries}\label{sec:limitations}

Algorithms based on multiple tries share the fundamental limitation of the Independent Metropolis-Hastings algorithm regarding convergence in settings where the importance weight function $w$ is unbounded. In such conditions, it is a well-known result that the Independent Metropolis-Hastings kernel is not geometrically ergodic \citep{mengersen1996rates}. This negative result extends to the algorithms introduced in \Cref{sec:algorithms} and based on multiple tries, regardless of the number of trials $k$. 

We start by proving \Cref{prop:limitations} on geometric ergodicity for the algorithms of \Cref{sec:algorithm-mtm,sec:algorithm-MIS,sec:algorithm-isir} in the case where $r^{\star}=\infty$.
\begin{proof}[Proof of \Cref{prop:limitations}]
  We will show that for all three kernels, the essential supremum of the holding probability $\gamma(\cdot)$ equals $1$. Since geometric ergodicity requires $\piesssup_{x \in \sX} \gamma(x) < 1$, this will conclude the proof.
    \begin{enumerate}
      \item For the ISIR kernel, the acceptance probability from state $x$ evaluates to $\ME[S_k/(r(x) + S_k)]$. Thus, the holding probability simplifies to:
  \[ \gamma_{\ISIR}(x) = 1 - \ME\!\left[\frac{S_k}{r(x) + S_k}\right] = \ME\!\left[\frac{r(x)}{r(x) + S_k}\right]. \]
  As $r(x) \to \infty$, the integrand $r(x)/(r(x)+S_k)$ converges pointwise to $1$. Since it is strictly bounded by $1$, the Dominated Convergence Theorem ensures that $\lim_{r(x)\to\infty} \gamma_{\ISIR}(x) = 1$.
      \item For the MIS kernel, the holding probability is $\gamma_{\MTMIS}(x) = 1 - \int H_k(\max\{r(x), r(y)\})\,\pi(\d y)$. Recall that $H_k(z)=k\ME[(z + S_{k-1})^{-1}]$. Because $z$ is in the denominator, $H_k$ is a strictly decreasing function. Since $\max\{r(x), r(y)\}\geq r(x)$ for all $y \in \sX$, we get $H_k(\max\{r(x), r(y)\}) \leq H_k(r(x))$. We deduce the upper-bound:
  \[1-\gamma_{\MTMIS}(x) = \int H_k(\max\{r(x), r(y)\})\,\pi(\d y) \leq \int H_k(r(x)) \pi(\d y) = k \ME\!\left[\frac{1}{r(x) + S_{k-1}}\right]. \]
  As $r(x) \to \infty$, the integrand $(r(x) + S_{k-1})^{-1}$ vanishes. By the Dominated Convergence Theorem, the upper bound goes to $0$, yielding $\lim_{r(x) \to \infty} \gamma_{\MTMIS}(x) = 1$.
      \item For the MIB kernel, the holding probability is $\gamma_{\MIB}(x)=1-\int E_k(x,y) \,\pi(\d y)$. Using the definition of $E_k(x, y)$, we can bound the minimum as follows:
  \[ 1 - \gamma_{\MIB}(x) = k \int \ME\!\left[\min\left\{\frac{1}{r(y) + S_{k-1}}, \frac{1}{r(x) + S_{k-1}^*}\right\}\right] \pi(\d y) \leq k \ME\!\left[\frac{1}{r(x) + S_{k-1}^*}\right]. \]
  Again, as $r(x) \to \infty$, this expectation vanishes by the Dominated Convergence Theorem. Thus, $\lim_{r(x) \to \infty} \gamma_{\MIB}(x) = 1$.
    \end{enumerate}

  In the case where $r^{\star} = \infty$, this shows that all three algorithms are such that the essential supremum of the holding probability is $1$, which concludes the proof.
\end{proof}

In addition to this result, \cite{yang2023convergence} establish that the convergence rate of MIS, shown to be the faster than those of MIB and ISIR in \Cref{sec:ordering}, is still slower than that of a simple $k$-thinned Independent Metropolis-Hastings scheme. While the original proof relied on intricate computations, we give a simple argument based on a convex ordering lemma.
\begin{lemma}\label{lem:convex-ordering}
    Let $m_1, \dots, m_k$ and $M_1, \dots, M_k$ be real constants. Let $\phi: [m_1, M_1]\times\cdots\times[m_k, M_k] \to \R$ be a measurable function which is convex with respect to each of its coordinate. If $(U_i)_{1\leq i \leq k}$ are independent random variables such that $U_i\in [m_i,M_i]$ almost surely for all $i\in\{1, \dots, k\}$, then
    \[
        \ME\!\left[\phi(U_1,\ldots,U_{k})\right] \leq \ME\!\left[\phi(U^*_1,\ldots,U^*_{k})\right],
    \]
    where $(U^*_i)_{1\leq i \leq k}$ are independent random variables such that for all $i \in \{1, \dots, k\}$, $U_i^*$ takes values in $\{m_i,M_i\}$ and has expectation $\ME[U_i^*]=\ME[U_i]$.
\end{lemma}
\begin{proof}
    Let $(m, M)\in\R^2$ be such that $m\leq M$. If $u\in [m,M]$, by writing $u=\frac{M-u}{M-m} m + \frac{u-m}{M-m}M$, for any convex function $g:\R\to\R$ we have:
    \[
        g(u) \leq \frac{M-u}{M-m} g(m) + \frac{u-m}{M-m}g(M).
    \]
    Hence, for any random variable $U$ taking values in $[m,M]$,
    \[
        \ME[g(U)] \leq \frac{M-\ME[U]}{M-m} g(m) + \frac{\ME[U]-m}{M-m}g(M) = \ME[g(U^*)]
    \]
    where $U^*$ is a random variable taking values in $\{m,M\}$ with expectation $\ME[U^*]=\ME[U]$. From this, the result follows straightforwardly by induction on $k$, using the independence of the $U_i$'s.
\end{proof}

We now formally prove that the rejection rate of the MIS algorithm is strictly greater than that of the $k$-thinned Independent Metropolis-Hastings algorithm, given by $\gamma^{\star}_{\IMH}=(1-1/r^{\star})^k$.
\begin{proposition} \label{prop:minor:gamma_mis}
  Assume that $r^{\star}<\infty$. The worst-case holding probability $\gamma^{\star}_{\MTMIS}=\piesssup \gamma_{\MTMIS}$ satisfies $\gamma^{\star}_{\MTMIS} \geq(1-1/r^{\star})^k$.
\end{proposition}
\begin{proof}
  For the MIS algorithm, the holding probability given a current state $x\in\sX$ is 
\[\gamma_{\MTMIS}(x) = 1 - k \iint \frac{\pi(y)}{\max\{r(x), r(y)\}+\sum_{j=1}^{k-1}r(y_j)}\left(\prod_{j=1}^{k-1} q(\d y_j)\right)\d y .\] 
Hence, the worst-case holding probability is \[\gamma^{\star}_{\MTMIS}=1-k\ME\!\left[\frac{1}{r^{\star} + \sum_{j=1}^{k-1} U_j}\right],\]
where $(U_j)_{1\leq j\leq k-1}$ are independent random variables that satisfy $\ME[U_j]=1$, and take values in $[0, r^{\star}]$. Applying \Cref{lem:convex-ordering} with the function $\phi$ defined by $\phi(u_1, \dots, u_{k-1})=1/(r^{\star}+\sum_{j=1}^{k-1} u_j)$ for $u_{1:(k-1)}\in[0, r^{\star}]^{k-1}$ yields
\[\gamma^{\star}_{\MTMIS}\geq 1-k\ME[\phi(U_1^*, \dots, U_{k-1}^*)],\]
where $U_1^*, \dots, U_{k-1}^*$ are independent random variables valued in $\{0, r^{\star}\}$ and such that $\ME[U_j]=1$. Using the integral identity $1/(1+S)=\int_0^1 t^S \d t$ and Fubini's theorem, we compute the expectation in the previous formula:
\begin{equation*}
  \ME[\phi(U_1^*, \dots, U_{k-1}^*)]=\frac{1}{r^{\star}}\ME\!\left[\int_0^1 t^{\sum_{j=1}^{k-1} U_j^*/r^{\star}}\d t\right]=\frac{1}{r^{\star}}\int_0^1 \ME\!\left[\prod_{j=1}^{k-1} t^{U_j^*/r^{\star}}\right]\d t. 
\end{equation*}
Since the random variables $t^{U_j^*/r^{\star}}$ are independent, the expectation of their product is the product of their expectation. Integrating the resulting formula yields
\[\ME[\phi(U_1^*, \dots, U_{k-1}^*)]=\frac{1}{r^{\star}}\int_0^1 \prod_{j=1}^{k-1}\ME\!\left[t^{U_j^*/r^{\star}}\right]\d t=\frac{1}{r^{\star}}\int_0^1 \left[\left(1-\frac{1}{r^{\star}}\right)+\frac{t}{r^{\star}}\right]^{k-1}\d t=\frac{1-(1-1/r^{\star})^k}{k}.\]

Substituting this expectation back into the lower bound for the worst-case holding probability, we obtain
\[\gamma_{\MTMIS}^{\star}\geq 1-k \left(\frac{1-(1-1/r^{\star})^{k}}{k}\right)=\left(1-\frac{1}{r^{\star}}\right)^{k}.\]
The right-hand side of this inequality is exactly the worst-case holding probability of the $k$-thinned Independent Metropolis-Hastings algorithm, which concludes the proof.
\end{proof}

\subsection{Ergodicity of the Independent Importance Markov Chain}\label{sec:iimc-ergodicity}

In contrast to algorithms based on multiple tries, which are not geometrically ergodic when the importance weight function is unbounded, the IIMC offers a more robust convergence profile. In this section, we prove \Cref{thm:ergodicity-imc} by relying on the atomic structure of the extended chain.

\subsubsection{Atomic Structure of the Independent Importance Markov Chain}

We start by analyzing the atomic structure of the IIMC kernel. Indeed, our analysis of its convergence properties relies on the fact that it produces an atomic Markov chain. We first recall the definition of an atom, and then we exhibit an atom for the kernel $P^{\IIMC}$.

\begin{definition}[Atom]
    Let $(X_n)_{n\in\MN}$ be a Markov chain on $(\sX, \mX)$ with transition kernel $P$, and let $\MP_x$ denote the probability on $(\sX^{\MN}, \mX^{\otimes\MN})$ induced by $P$ given $\{X_0=x\}$.
    \begin{enumerate}[label=$(\roman*)$]
      \item A set $\uA\in\mX$ is an atom if there exists a probability $\nu\in\MM_1(\sX, \mX)$ such that $P(x, \cdot)=\nu(\cdot)$ for all $x\in\uA$.
      \item We say that the atom $\uA$ is accessible if the return time $\sigma_{\uA}=\inf\setdef{n\geq1}{X_n\in\uA}$ satisfies $\MP_x(\sigma_{\uA}<\infty)>0$ for all $x\in\sX$.
      \item We say that an atom $\uA$ is aperiodic if $\mathrm{gcd}\setdef{n \geq 1}{P^n(y, \uA)>0}=1$ for all $y\in\uA$.
    \end{enumerate}
\end{definition}

\begin{proposition}\label{prop:atom}
  Assume that $q(\setdef{y \in \sX}{w_\eta(y)\notin \MN})>0$. The set $\uA=\sX \times\{0\}$ is an accessible, aperiodic atom for the kernel $P_{\IIMC}$.
\end{proposition}
\begin{proof}
  We prove the three properties sequentially: $(i)$ $\uA$ is an atom for $P_{\IIMC}$, $(ii)$ it is accessible, and $(iii)$ it is aperiodic.
    \begin{enumerate}[label=$(\roman*)$]
    \item \textit{Atom:} Consider any state $(x, 0) \in \uA$. The IIMC algorithm proposes a candidate $y \sim q$, which is drawn independently of the current state $(x, 0)$. Furthermore, the number of replicas $K$ drawn from $R(y, \cdot)$ is also independent of the current state. Consequently, the transition probability $P_{\IIMC}((x,0), \cdot)$ is identical for all $x \in \sX$.
    \item \textit{Accessibility:} Any state $(x, m)$ with $m \geq 1$ will transition deterministically to $(x, m-1)$, decreasing the counter until it reaches $(x, 0)\in\uA$ after exactly $m$ steps. Therefore, any chain produced by $P_{\IIMC}$ is guaranteed to reach the set $\uA$ in a finite number of steps from any state in $\sX \times \MN$.
    \item \textit{Aperiodicity:} Starting from a state in $\uA$, the return time to the atom is the number of replicas generated for the next accepted proposal. By definition, given a proposal $y$, the replica count $K$ is supported on $\{\lfloor w_\eta(y) \rfloor, \lfloor w_\eta(y) \rfloor + 1\}$. By the assumption that $q(\{y \in \sX : w_\eta(y) \notin \mathbb{N}\}) > 0$, there is a non-zero probability of drawing a candidate $y$ such that the fractional part $\langle w_\eta(y) \rangle$ is positive. Therefore, the probability of the event $\{K=\lfloor w_{\eta}(y)\rfloor +1\}$ is non-zero. In particular, the replication kernel assigns positive probabilities to two consecutive integers. The greatest common divisor is $1$, which grants aperiodicity.
    \end{enumerate}
\end{proof}

In what follows, we establish polynomial and geometric ergodicity of the IIMC under different moment conditions. These results are obtained by applying \cite[Theorems 13.3.1 and 13.3.3]{douc2018markov}, which require the kernel to have an accessible, aperiodic atom. \Cref{prop:atom} thus provides the foundation to apply these general theorems. The proofs below focus on exploiting moment conditions on the importance weights to guarantee finite expected return times.

\subsubsection{Polynomial Ergodicity with a Polynomial Moment Condition}

The first result on the ergodicity of $P_{\IIMC}$ uses a mild moment condition on the importance weights to ensure a polynomial rate of convergence.

In what follows, $\MP^{\IIMC}_{(x, m)}$ denotes the probability on $((\sX\times\MN)^{\MN}, (\mX\otimes\mP(\MN))^{\otimes\MN})$ induced by the Markov chain $((X_n, M_n))_{n\geq 1}$ with kernel $P_{\IIMC}$ and starting from $(x, m)$. Additionally, $\ME^{\IIMC}$ denotes the associated expectation.

\begin{theorem}\label{thm:polynomial-ergodicity}
  For some $p>1$, assume the importance weight has a finite $p$-th moment under the proposal distribution, i.e.,
  \begin{equation}\label{eq:polynomial-assumption}
    \int r(x)^p q(\d x) <\infty.
  \end{equation}
  Then, for any $\eta>0$, the IIMC kernel is polynomially ergodic. Specifically, there exists a constant $C$ such that for any starting state $(x,m)\in \sX\times \MN^*$, we have 
  \begin{equation}\label{eq:polynomial-rate-1}
    \sum_{n=0}^{\infty}(n+1)^{p-1}\| \MP^{\IIMC}_{(x, m)}(X_n\in \cdot\,)-\pi(\cdot)\|_{\TV} \leq C (m+1)^{p}.
  \end{equation}
\end{theorem}
\begin{remark}
Recent work by \citet{deligiannidis2024importance} also establishes polynomial convergence guarantees, with rate $n^{p-1}$, under a similar moment assumption of order $p$ for Particle Independent Metropolis--Hastings. However, this algorithm relies on fundamentally different principles from IIMC. For the latter algorithm, as shown in \eqref{eq:polynomial-rate-1}, the dependence on the initial state $(x,m)$ is polynomial, namely of order $(m+1)^p$, and depends only on $m$, not on $x$. This reflects the fact that $m$ also represents the first renewal time. This contrasts with the Markov kernels $P_\MTMIS$, $P_\MIB$ and $P_\ISIR$, all of which can be written as
$$
P(x,\mathrm{d}y)=\gamma(x)\delta_x(\mathrm{d}y)+(1-\gamma(x))\,T(x,\mathrm{d}y).
$$
As discussed previously, if $\pi$ is diffusive and invariant for $P$, then
$$
\|P^n(x,\cdot)-\pi(\cdot)\|_{\TV}\geq \gamma(x)^n.
$$
Moreover, whenever $r^\star=\infty$, one can choose $x$ so that $\gamma(x)$ is arbitrarily close to $1$. Consequently, any (possibly polynomial) upper bound on the total variation distance for these kernels must necessarily exhibit a dependence on the initial state that is at least of order $\gamma(x)^n$, which may decay arbitrarily slowly for poorly chosen initial points. 
\end{remark}

\begin{proof}
  We apply the criterion from \cite[Theorem 13.3.3]{douc2018markov} to the extended chain, which immediately implies \eqref{eq:polynomial-rate-1}. Let $\sigma_{\uA}$ denote the return time to the atom $\uA=\sX\times\{0\}$. For any $n\in\MN$, let $\beta_0(n)=\sum_{k=0}^n(k+1)^{p-1}$. We must verify that $\ME^{\IIMC}_{\uA}[\beta_0(\sigma_{\uA})]<\infty$, where $\ME^{\IIMC}_{\uA}$ denotes the expectation conditional on the chain starting from the atom $\uA$. Note that $\beta_0(n)\asymp(n+1)^p$, hence we need to prove that $\ME^{\IIMC}_{\uA}[\sigma_{\uA}^p]<\infty$.
  
  As shown in \Cref{app:iimc}, for any $x\in\sX$ and $m\in\MN^*$, we have \[P_{\IIMC}((x, 0), \d y\times\{m\})=\frac{R(y, m+1) \, q(\d y)}{1-\int R(y', 0) \, q(\d y')}.\]
  Letting $Z=1-\int R(y', 0)\, q(\d y')$, we deduce
  \[\ME^{\IIMC}_{\uA}[\sigma_{\uA}^p]=\frac{1}{Z}\int\left(\sum_{m=1}^\infty m^p  R(y, m) \right)q(\d y)\leq \frac{1}{Z}\int (\eta r(y) + 1)^p q(\d y),\]
  where the upper-bound is valid since the replica count is upper-bounded by $\eta r(y) + 1$.
  By assumption on $r$, the integral on the right-hand side is finite. Hence, $\ME^{\IIMC}_{\uA}[\sigma_{\uA}^p]<\infty$, which implies the result.
\end{proof}

\subsubsection{Geometric Ergodicity with Unbounded Importance Weights}

Under a stronger exponential moment condition on the importance weights, it is possible to obtain not only polynomial, but geometric ergodicity for the IIMC, in a setting where none of the multiple-try algorithms (\Cref{sec:algorithm-isir,sec:algorithm-mtm,sec:algorithm-MIS}) are geometrically ergodic (\Cref{prop:limitations}). 

Note that \cite[Theorem 7]{andral2024importance} establishes geometric ergodicity under assumption (H3), which can be formulated in the present setting as the existence of some $\beta_0>1$ such that
\[
\sup_{x\in\mathcal{X}} \int \beta_0^n R(x,\mathrm{d}n)<\infty.
\]
In the independent case considered here, assuming that $r^\star=\infty$, we have
\[
\sup_{x\in\mathcal{X}} \int \beta_0^n R(x,\mathrm{d}n)=
\sup_{x\in\mathcal{X}}
\left[
\mathrm{e}^{\lfloor \eta r(x)\rfloor}\bigl(1-\langle \eta r(x)\rangle\bigr)
+
\mathrm{e}^{\lfloor \eta r(x)\rfloor+1}\langle \eta r(x)\rangle
\right]
= \infty.
\]
Therefore, \cite[Theorem 7]{andral2024importance} cannot be used to establish geometric ergodicity in our setting, and a different approach is required.
 
We use the notation as in \Cref{thm:polynomial-ergodicity}. 
\begin{theorem}\label{thm:geometric-ergodicity}
  Assume there exists $\lambda > 0$ such that
  \begin{equation}\label{eq:geometric-assumption}
    \int \exp(\lambda r(x))\, q(\d x)<\infty.
  \end{equation}
  Then, for any $\eta>0$, the kernel $P_{\IIMC}$ is geometrically ergodic. Specifically, let $\beta=e^{\lambda/\eta}$. There exist $\xi>1$ and $C<\infty$ such that for any starting state $(x, m) \in \sX\times\MN$, we have
  \begin{equation}\label{eq:geometric-rate-1}
    \sum_{n=0}^{\infty}\xi^n\|\MP^{\IIMC}_{(x,m)}(X_n\in \cdot\,)-\pi(\cdot)\|_{\TV}\leq C \beta^m.
  \end{equation}
\end{theorem}
\begin{proof}
  We rely on \cite[Theorem 13.3.1]{douc2018markov}. Since \Cref{prop:atom} already provides the atomic structure needed for the theorem, it suffices to show that $\ME^{\IIMC}_{\uA}[\beta^{\sigma_{\uA}}]<\infty$ for some $\beta>1$, where $\ME^{\IIMC}_{\uA}$ denotes the expectation conditional on the chain starting at the atom.
  
  By the same arguments as in the proof of \Cref{thm:polynomial-ergodicity}, for any $\beta$ we have
  \[\ME^{\IIMC}_{\uA}[\beta^{\sigma_{\uA}}]=\frac{1}{Z}\int \left(\sum_{m=1}^{\infty}\beta^m  R(y, m)\right)q(\d y),\]
  where $Z=1-\int R(y', 0)\, q(\d y')$. For a candidate $y\in\sX$, the replica count is in $\{\lfloor w_\eta(y) \rfloor, \lfloor w_\eta(y) \rfloor + 1\}$. That is, given $y$, we have $m\leq\eta r(y)+1$. It follows that, choosing $\beta=e^{\lambda/\eta}>1$, we have
  \[\ME^{\IIMC}_{\uA}[\beta^{\sigma_{\uA}}] \leq \frac{\beta}{Z} \int \beta^{\eta r(y)} q(\d y).\]
  The assumption in  \eqref{eq:geometric-assumption} implies $\ME^{\IIMC}_{\uA}[\beta^{\sigma_{\uA}}]<\infty$, which concludes the proof.
\end{proof}

In particular, a direct corollary of this theorem is the uniform ergodicity of the kernel $P_{\IIMC}$ in the case $r^{\star}<\infty$, and assuming that the initial state $(x, m)$ is such that $m\leq\lfloor\eta r^\star\rfloor+1$. Indeed, in this setting, the right-hand side of \eqref{eq:geometric-rate-1} is upper-bounded by $C\beta^{\lfloor\eta r^\star\rfloor+1}$, thus we obtain uniform ergodicity. Recall that the same assumption allowed us to obtain exact rates for the multiple-try algorithms; see \Cref{thm:rates}. We shall compare these exact rates against those of IIMC in \Cref{sec:experiments}.
\begin{corollary}
  Assume that $r^{\star}<\infty$ and the state space is restricted to accessible counters, i.e., $\sX\times\{0, \dots, \lfloor\eta r^\star\rfloor+1\}$. Then, for any $\eta>0$, the kernel $P_{\IIMC}$ is uniformly ergodic.
\end{corollary}

We can in fact derive a stronger result for IIMC in the case $r^{\star}<\infty$. Indeed, choosing $\eta$ small enough as to only allow replica counts in $\{0, 1\}$ makes running a single step of $P_{\IIMC}$ algorithmically equivalent to rejection sampling. This is formalized in the following proposition.

\begin{proposition}\label{prop:rejection-sampling}
  Assume $r^{\star}<\infty$ and set $\eta< 1/r^{\star}$. From any state $(x, 0)\in\sX\times\{0\}$, the kernel $P_{\IIMC}$ transitions to the target distribution $\pi$ while keeping the replica count at zero:
  \[P_{\IIMC}((x, 0), \d y\times \MN)=P_{\IIMC}((x, 0), \d y\times \{0\})=\pi(\d y).\]
  Consequently, the sequence $X_1, X_2, \dots$ generated by the chain are i.i.d. draws from $\pi$.
\end{proposition}
\begin{proof}
   By definition, $w_\eta(y)=\eta r(y)$ for all $y\in\sX$. With $\eta< 1/r^{\star}$, we have $w_\eta(y)\leq 1$. Consequently, the integer part is $\lfloor w_\eta(y) \rfloor = 0$, and the replication kernel $R(y, \cdot)$ concentrates its mass entirely on $\{0, 1\}$, with $R(y, 1)=\eta \pi(y)/q(y)$ and $R(y, 0)=1-\eta \pi(y)/q(y)$. From the derivations in \Cref{app:iimc},
   \[P_{\IIMC}((x,0), \d y \times \{m\})=\frac{R(y, m+1)q(\d y)}{1 - \int R(y', 0)q(\d y')}.\]
   The denominator evaluates to 
   \[1-\int R(y', 0)q(\d y') = 1-\int \left(1 - \eta \,\frac{\pi(y')}{q(y')}\right) q(\d y') = \eta \int \pi(\d y') = \eta.\]
   In the numerator, since the maximum replica count is $K=1$, we have $R(y, m+1)=0$ for all $m\geq 1$. Thus, $P_{\IIMC}((x,0), \d y \times \{m\}) = 0$ for these values. Finally, when $m=0$, we have:
   \[P_{\IIMC}((x,0), \d y \times \{0\})=\frac{R(y, 1)\,q(\d y)}{\eta}=\frac{\eta\, \frac{\pi(y)}{q(y)}\, q(\d y)}{\eta}=\pi(\d y).\]
   This shows that the chain can only return to a counter state of zero, with the spatial component transitioning according to the target $\pi$.
\end{proof}
\begin{remark}
  This transition mechanism corresponds to the rejection sampling algorithm.
\end{remark}

We conclude this section on the IIMC with a result that will be helpful in the following part, dedicated to numerical comparisons of the rates obtained for the various algorithms studied in this work. While we have a general result for the first three schemes (\Cref{thm:rates}), it does not apply to the IIMC. Therefore, we need to derive the rates individually for this last algorithm.

\begin{proposition}\label{prop:companion}
  Assume $r^{\star}<\infty$, $\eta>0$, and let $D=\lfloor\eta r^{\star}\rfloor$. For $k\in\{0, \dots, D\}$, define $p_k$ as the unconditional probability of generating exactly $k$ replicas from a proposal, i.e.,
  \[p_k = \int \left[ \one\{\lfloor w_\eta(y)\rfloor=k\} (1 - \langle w_\eta(y) \rangle)+\one\{\lfloor w_\eta(y) \rfloor = k - 1\} \langle w_\eta(y) \rangle \right] q(\d y).\]
  Furthermore, let $c_k = p_k / (1 - p_0)$. The exact convergence rate of the IIMC, $\rho_{\IIMC}$, is the second-largest root modulus of the degree $D+1$ polynomial
  \[P(\lambda)=\lambda^{D+1}-c_0\lambda^{D} - c_1\lambda^{D-1}-\cdots-c_{D-1}\lambda-c_D.\] 
  Specifically, $\rho_{\IIMC}=\max\setdef{|\lambda|}{P(\lambda)=0, \lambda \neq 1}$.
\end{proposition}
\begin{proof}
  By \Cref{prop:atom}, the set $\uA=\sX\times\{0\}$ is an accessible, aperiodic atom, meaning the chain regenerates upon each visit. Since $r^{\star}<\infty$, the return time $\sigma_{\uA}$ to the atom is at most $D$. The distribution of the return time is characterized, for $k\in\{0, \dots, D\}$, by $\MP(\sigma_{\uA} = k)=c_k$. By \cite[Theorem 8.2.9]{douc2018markov}, the geometric convergence rate of this regenerative process is identical to that of an auxiliary finite Markov chain on $\{0, \dots, D\}$ that tracks the time remaining until the next renewal. The transition matrix of the countdown process is the companion matrix $\bC$ given by
  \[\bC=\begin{pmatrix} c_0 & c_1 & c_2 & \dots & c_{D} \\ 1 & 0 & 0 & \dots & 0 \\ 0 & 1 & 0 & \dots & 0 \\ \vdots & \vdots & \ddots & \ddots & \vdots \\ 0 & 0 & \dots & 1 & 0 \end{pmatrix}.\]
  Therefore, the exact convergence rate is given by the modulus of the second-largest eigenvalue of $\bC$, i.e., the second-largest root modulus of the characteristic polynomial.
\end{proof}

\section{Numerical Illustrations}\label{sec:experiments}

We conduct experiments in two different settings to compare the algorithms studied in this paper. First, we consider the case of bounded importance weights, i.e., $r^{\star}<\infty$. Then, we focus on a case where the importance weights are unbounded, but have an exponential moment as assumed in \Cref{thm:geometric-ergodicity}.

\subsection{Bounded Importance Weights}\label{sec:numerical-bounded}

\subsubsection{Exact Rates Comparison}

We set a $d$-dimensional Gaussian target $\pi=\mN(0, \Id)$, and choose a proposal $\mN(0, \sigma^2\Id)$ with $\sigma^2=5$. This choice ensures bounded importance weights. In particular, the maximum importance weight is given by $r^{\star}=\sigma^d=5^{d/2}$ and occurs at the point $x=0$. We compare the exact rates predicted by the theory for the three algorithms based on multiple tries, and the IIMC. We also add $k$-thinned Independent Metropolis-Hasting as a reference. To ensure a fair comparison, we match the throughput of the algorithms. We define a budget based on the number of samples from the proposal.

Let $B$ be the total budget of samples drawn from the proposal distribution $q$. We analyze how many Markov chain steps each algorithm produces given this fixed budget. Algorithms based on multiple tries use a fixed batch of proposals to produce a single transition. Specifically, they draw $k$ proposals, or $2k-1$ for the Independent Balancing variant, to output one retained sample. Given a budget $B$, the chain length is $B/k$. The IIMC operates differently. For a stream of $B$ proposals, the algorithm generates a random number of replicas $K_i$ for each proposal $y_i$. The total length of the chain is the sum of these replicas, hence the expected length of the chain equals $\eta B$. In the experiment, we set $\eta = 1/k$ to guarantee a fair comparison. This places the IIMC in a high-rejection regime, where the scaled importance weight $w_\eta(y)=r(y)/k$ is small. The number of replicas will tend to be small, hence the algorithm will try many proposals ($k$ on average) to find one that generates a positive number of replicas.

We use \Cref{prop:exact-rates} to obtain the expressions of the exact convergence rates for the three algorithms based on multiple tries. These expectations are estimated by Monte-Carlo, using \num{100000} samples.

\begin{figure}[h!]
  \caption{Geometric convergence rates as functions of the budget parameter $k$ (left) and dimension $d$ (right), for $\sigma^2=5$, estimated by Monte Carlo with $n=10^5$ samples. Left: fixed dimension $d=3$; for MIB the curve is plotted against its true cost $2k-1$ and truncated to the range of the other methods. Right: fixed budget $k=9$ (with $\eta=1/k$ for IIMC); notice the orderings $\rho_{\MTMIS}\leq\rho_{\ISIR}$ and $\rho_{\MTMIS}\leq\rho_{\MIB}$ from \Cref{thm:ordering}.}
  \includegraphics[width=\linewidth]{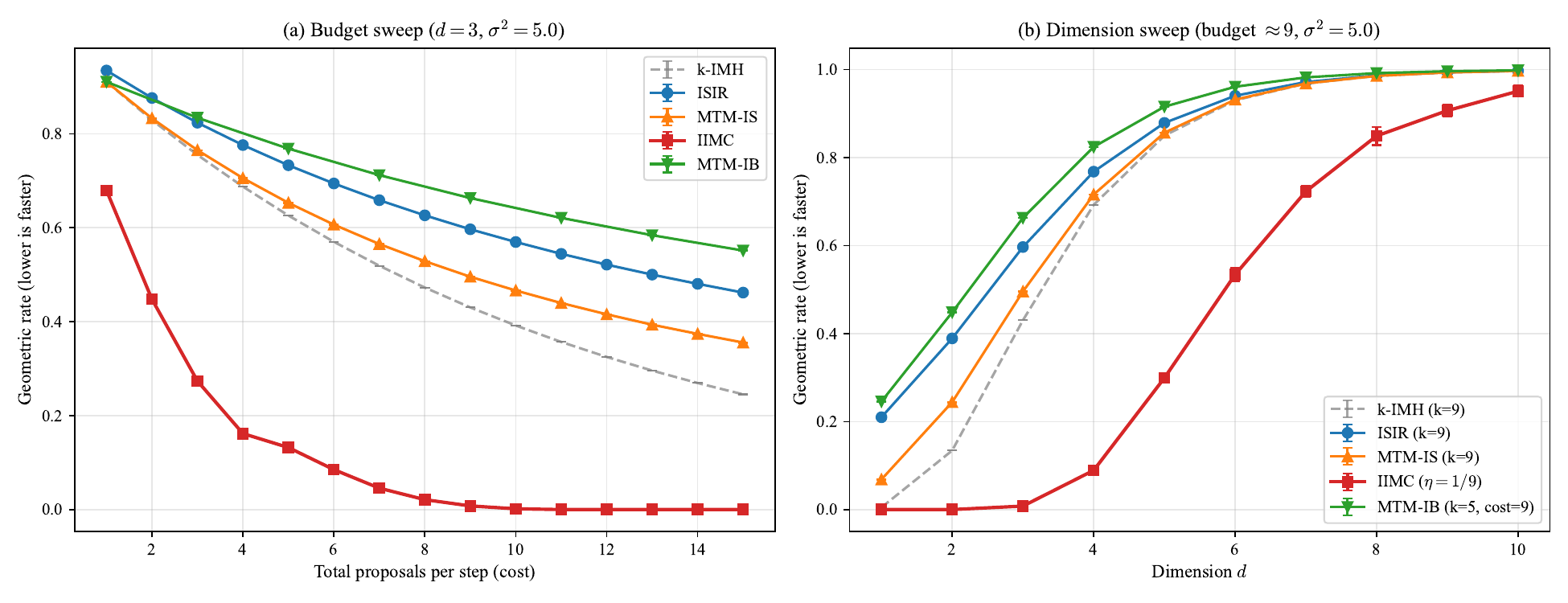}
    \label{fig:experiment-1}
\end{figure}

The results are reported in \Cref{fig:experiment-1}.

\begin{remark}\label{rem:exp-1}
  Throughout this section, computational cost is measured in draws from the proposal $q$, each of which entails one evaluation of the unnormalized weight $w$. This is the dominant cost in the regime motivating this work, where $\pi$ is expensive to evaluate. Under a budget of $B$ proposals, the multiple-try schemes produce a chain of length $B/k$ (and $B/(2k-1)$ for MIB), while the IIMC produces a chain with \emph{expected length} equal to $\eta B$. Setting $\eta=1/k$ thus equalizes the expected number of chain steps per proposal, and the rates compared below quantify, at equal cost per step, the speed at which each chain forgets the initial conditions. Setting $\eta=1/k$ across all experiments allows us to fairly compare the various methods. However, equal (expected) chain length does not mean equal statistical content: an IIMC step may be an exact replica of the current state and carries no fresh information, whereas every multiple-try step is built from $k$ fresh proposals (except for ISIR which can reuse a sample with a certain probability). Thus, the IIMC kernel may dominate in convergence rates but not in asymptotic variance. We address this in the following experiment.
\end{remark}

\subsubsection{Mean Squared Error Decomposition of the Ergodic Mean}

To directly address the caveat identified in the previous remark, we compare the five algorithms by evaluating the squared bias, variance, and Mean Squared Error (MSE) of the ergodic mean under a matched total proposal budget $B$. For $k$-IMH, MIS, ISIR, and IIMC (with $\eta=1/k$) each outer iteration costs $k$ proposals; MIB costs $2k-1$, since it draws $k-1$ additional reference proposals per iteration. Given a total budget $B$, each method is therefore run for $N(k)=\lfloor B/i_k\rfloor$ iterations, $i_k\in\{k, 2k-1\}$, and we sweep $k\in\{1,2,3,5,7,10,15,20,30,50,75,100\}$ at fixed $B=4\,000$, so that points at the same $k$ are directly comparable across methods. Given a test function $h$ and the true expectation $\mu^\star=\ME_\pi[h]$, the estimator for chain $c$ at budget $k$ is the total ergodic average $\hat\mu_c(k)=N(k)^{-1}\sum_{\ell=1}^{N(k)} h(X_{\ell,c})$. To compute the MSE, we partition the $n=1\,000$ chains into $G=10$ groups of size $m=100$. In each group $g$, we compute
\[\bar\mu_{g}(k)=m^{-1}\sum_{c=1}^m \hat\mu_{c}(k), \quad\text{and}\quad v_{g}(k) = (m-1)^{-1}\sum_{c=1}^m (\hat\mu_{c}(k)-\bar\mu_{g}(k))^2.\]
We report the squared bias, the variance $v_g(k)$, and the MSE (their sum). Point estimates and bars corresponding to $\pm1$ standard error of the mean (SEM) are computed across the $G=10$ groups. We take $\pi = \mN(0, \Id)$ and $q = \mN(0, \sigma^2 \Id)$ with $\sigma^2=4$ and $d=10$. We initialize every chain at $x_0=0$, the global maximizer of $r$. We use the two test functions $h:x\mapsto x_1^2$ and $h(x)=d^{-1}\sum_i\cos(x_i)$.

\begin{figure}[h!]
\caption{Bias-variance decomposition of the ergodic mean estimator in the bounded Gaussian regime ($d=10$, $\sigma^2=4$, $x_0=0$), against per-step proposals $k=1/\eta$ at fixed total budget $B=4\,000$. Rows: test functions $h(x)=x_1^2$ and $h(x)=d^{-1}\sum_i\cos(x_i)$. Columns: squared bias, variance, MSE. We run $n=1\,000$ chains split into $G=10$ groups, bars are $\pm1$ SEM. IIMC outperforms the other kernels in both squared bias and variance at every budget.}
\includegraphics[width=\linewidth]{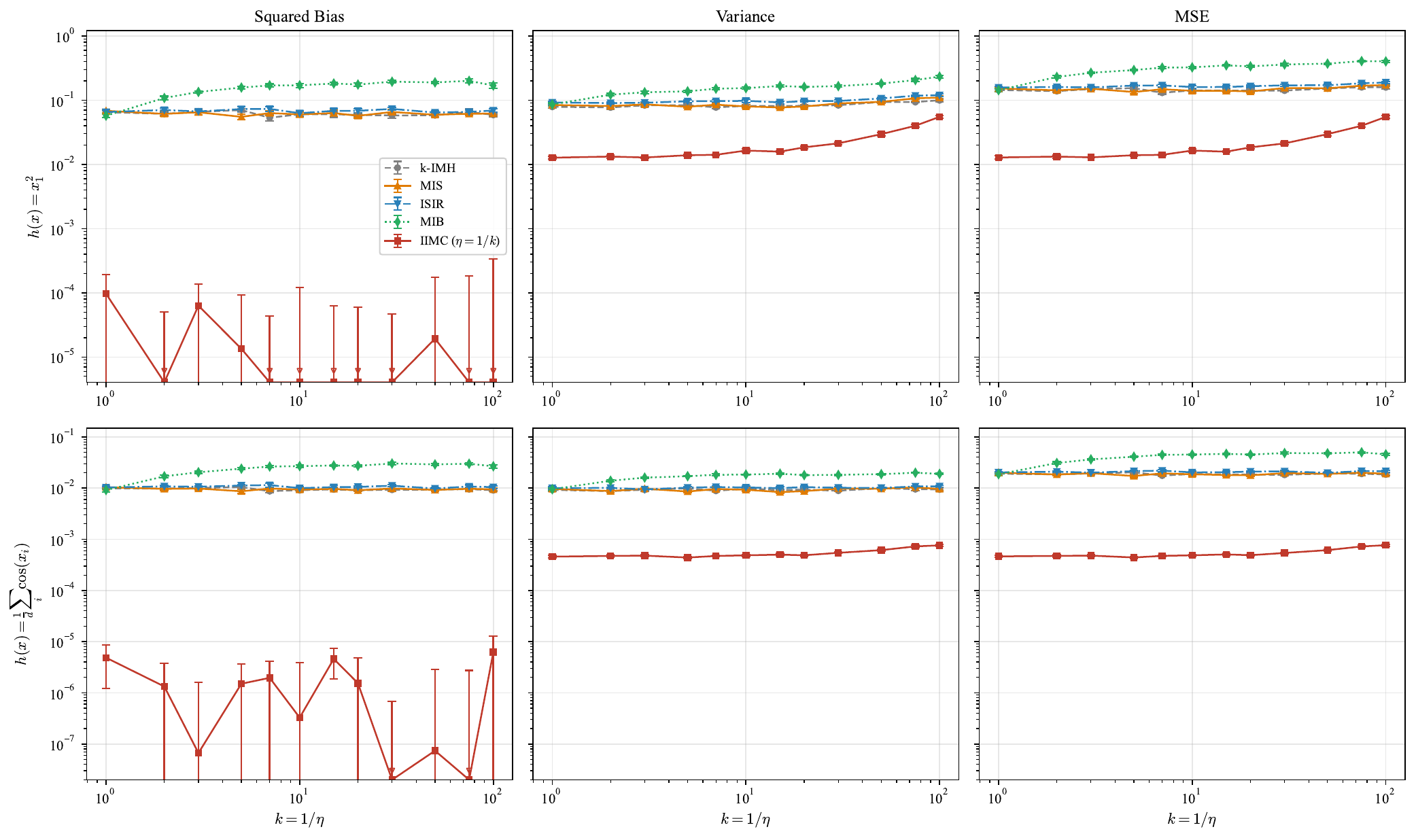}
\label{fig:mse-bounded}
\end{figure}

\Cref{fig:mse-bounded} tends to confirm the Peskun hierarchy of \Cref{thm:ordering} in asymptotic variance, even though we only use finite-sample approximations. MIB, which is Peskun-dominated by MIS, has visibly the highest variance of the four multiple-try kernels for both test functions, while MIS sits marginally below ISIR throughout. IIMC's variance lies roughly an order of magnitude below all multiple-try algorithms at every tested $k$. The squared bias panel reveals a further effect of the fixed-budget: bias for the multiple-try kernels tends to increase with $k$, since larger $k$ trades chain iterations for tries-per-iteration under a fixed budget. The effect is most visible on the MIB line, since it uses twice the amount of samples at each iteration.
On the other hand, IIMC's bias remains close to the numerical noise floor across all choices of $k=1/\eta$, thanks to the renewal mechanism. As a result, IIMC achieves the lowest MSE of all five kernels at every tested budget, for both test functions.

\subsubsection{Tradeoffs in the choice of $\eta$ under bounded weights}

We isolate $\IIMC$ to study how the choice of $\eta$ affects the MSE against a fixed total proposal budget $B$, and whether the estimator is evaluated over the full simulated chain or only a fixed-length trailing window. The target is a bimodal Gaussian mixture, $\pi(x)=0.5\mN(x; \mu, 1)+0.5\mN(x;-\mu, 1)$, setting $\mu=5$, and the proposal $q=\mN(0,\sigma^2)$, $\sigma=7$. We compute the MSE for $h:x\mapsto x$ and $\mu^\star=\mu^2+\sigma_\pi^2$ for $h:x\mapsto x^2$. Chains are started from $x_0\in\{-\mu,0,\mu,2\mu\}$.

A fixed budget $B=10\,000$ translates to approximately $N(\eta)\approx B\eta$ steps. Alongside the full-chain average $\hat h_\mathrm{full}=N(\eta)^{-1}\sum_{\ell=1}^{N(\eta)}h(X_\ell)$, we report a windowed average $\hat h_T = t_\mathrm{eff}^{-1}\sum_{\ell=N(\eta)-t_\mathrm{eff}+1}^{N(\eta)} h(X_\ell)$ over a fixed window $t_\mathrm{eff}=\min(T,N(\eta))$, $T=100$, that does not grow with $\eta$. 

\begin{figure}[h!]
\caption{MSE of the $\IIMC$ estimator on the bimodal Gaussian mixture. Top: full-chain average, flat for $\eta\gtrsim1$ and rising toward small $\eta$ as the fixed budget constrains the number of chain steps. Bottom: average over the last $T=100$ steps only, showing an optimum. The MSE is worse at large $\eta$ because the chain replicates many samples, and at very small $\eta$ when there are not enough samples to fill the window. We run $n=1\,000$ chains split into $G=10$ groups, error bars indicate $\pm1$ SEM.}
\includegraphics[width=\linewidth]{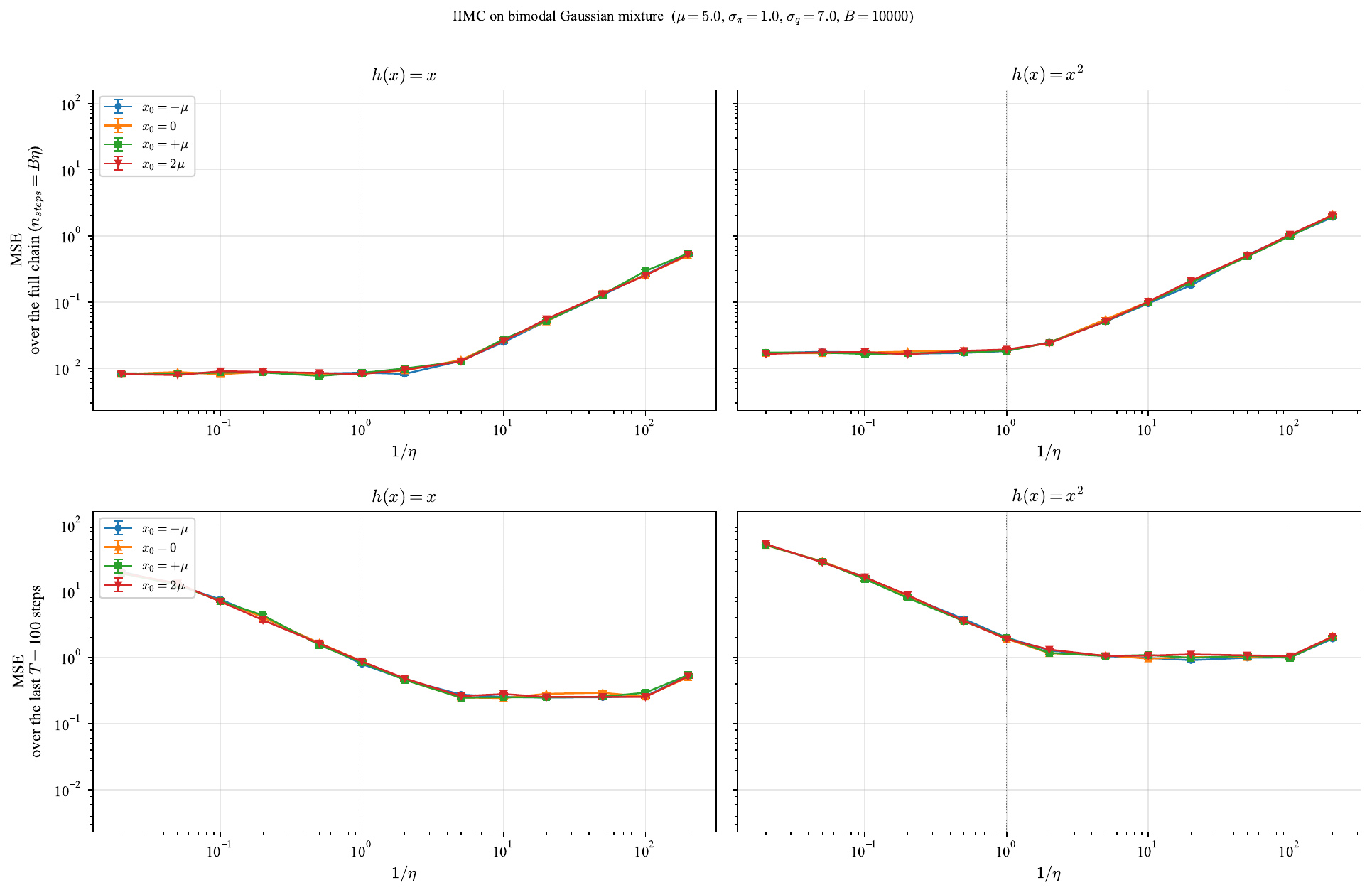}
\label{fig:iimc-mixture-eta}
\end{figure}

\Cref{fig:iimc-mixture-eta} shows a two-regime behavior. The full-chain row is flat for $\eta\gtrsim1$ and rises only toward small $\eta$ (note that the $x$-axis is $1/\eta$): the fixed-budget bottleneck falls on small $\eta$, since it is expensive in proposals per step. The bottom row shows an optimum, MSE is worst at large $\eta$, where the chain remains at a single mode for longer than the window length, and worst again at very small $\eta$, where $N(\eta)$ falls below $T$ and the window cannot be filled.

\subsubsection{Efficiency Comparison}

We now study the efficiency of IIMC and compare it against MIS and $k$-IMH. Specifically, we are interested in the number of samples consumed by the various methods at each step to reach a theoretical uniform rate of convergence smaller than a certain threshold, which we set to $0.5$.

Recall that for $\pi = \mN(0, \Id)$, $q = \mN(0,\sigma^2 \Id)$ with $\sigma^2 = 5$, we have $r^\star = \sigma^d = 5^{d/2}$, which grows exponentially with the dimension. For $k$-IMH the uniform convergence rate is $\rho=(1 - 1/r^\star)^k$, so achieving $\rho\leq 1/2$ requires $k^\star(d) = \lceil \log(1/2) / \log(1 - 1/r^\star) \rceil \approx r^\star \log 2 = 5^{d/2} \log 2$. Intuitively, from a state $x$ such that $r(x)=r^\star$, the probability that a fresh proposal $Y\sim q$ is accepted is $\ME_q[r]/r^\star=1/r^\star$, hence the chain remains trapped around such states for approximately $r^\star$ steps on average. The only way to reduce $\rho$ is to force enough proposals per step to overcome this effect, which has a cost scaling as $r^\star$. MIS behaves similarly: for large $k$, approximating the sum in the expectation given in \Cref{prop:exact-rates} gives a rate roughly equal to $(r^\star - 1)/(r^\star + k - 1)$, which translates to $k^\star \approx r^\star - 1$, scaling once again as $5^{d/2}$. IIMC can partially mitigate this bottleneck because of its renewal structure. The convergence rate is not simply limited by the worst-case weight $r^\star$ but by the distribution of the replica count $K$, which is in turn controlled by $r_{\eta}$ and thus by the hyperparameter $\eta$. As a result, the proposals-per-step cost for IIMC required to obtain $\rho=0.5$, while still growing exponentially with the dimension, is significantly lower than for the other methods we consider. 

Computationally, the exact required budget $k^\star$ for $k$-IMH is obtained analytically. The optimal budgets for $k$-IMH, MIS, MIB, ISIR, and IIMC are estimated, using $200\,000$ samples per evaluation. For multiple-try methods, we apply a binary search over integer values of $k$. For IIMC, we identify the optimal continuous scaling parameter $\eta^\star$ using a coarse grid search followed by bisection refinement. To account for the stochastic noise inherent in these numerical estimations, the process is repeated across $5$ independent runs to compute means and standard deviations. By plotting these convergence budgets against the dimension, we can interpret the efficiency of each method as the dimension grows: a shallower slope indicates better scaling.

\begin{figure}
  \caption{Minimum proposals per chain step needed to achieve a convergence rate $\rho\leq 0.5$ against the dimension $d$, for $\sigma^2=5$. The $k$-IMH threshold is analytic; MIS, MIB and ISIR are found by binary search ($n=2\times10^5$); the IIMC cost $1/\eta^\star$ is found similarly but the bisection is on $\log\eta$ ($12$ iterations, $n=2\times10^5$ per evaluation). Dotted curves are the analytic $k$-IMH rate $5^{d/2}\log 2$ and the empirical fit $e^{0.52d}$ for IIMC. On the log scale, $k$-IMH and the multiple-try schemes grow in parallel as approximately $5^{d/2}$; the IIMC exponent is roughly $35\%$ smaller, giving a ratio $k^\star_{k\mathrm{-IMH}}/(1/\eta^\star_{\IIMC})$ exceeding $10\times$ by $d=7$.}
  \label{fig:experiment-7}
  \includegraphics[width=\linewidth]{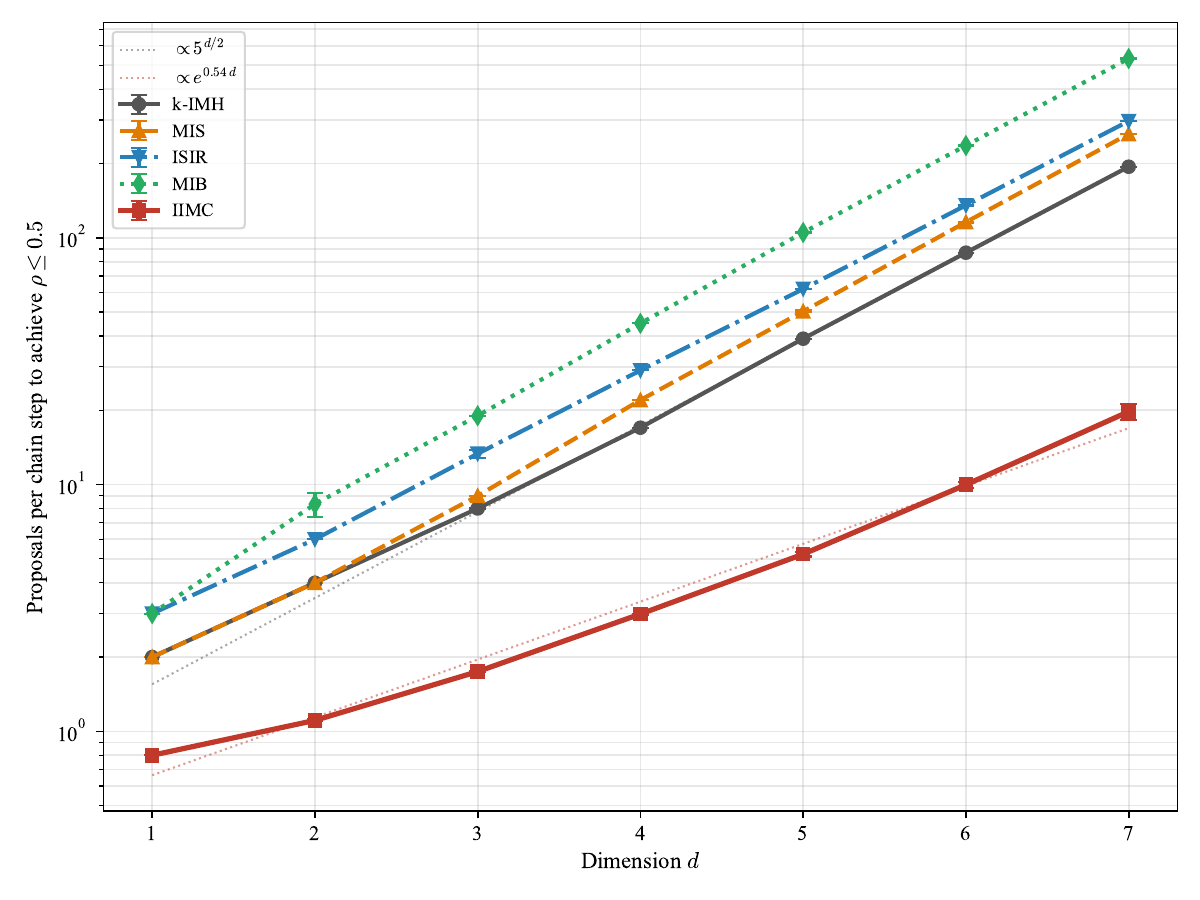}
\end{figure}

Note that in \Cref{fig:experiment-7}, at $d=1$ the IIMC uses less than $10^0=1$ proposal for $1$ chain step, thanks to the replication system. The optimal value of $\eta$ for IIMC is not one that recovers the perfect sampling regime (see \Cref{prop:rejection-sampling}). This is because the benchmark in \Cref{fig:experiment-7} is simply to achieve a convergence rate of $\rho\leq 0.5$, whereas achieving perfect sampling comes at a large computational cost because $\eta$ must be tiny. Therefore, the expected chain length for $B$ proposals, $\eta B$, becomes very small. Increasing $\eta$ beyond $1/r^\star$ allows the algorithm to become more efficient by accepting more samples and generating more replicas. The optimal $\eta^\star$ found by the bisection search balances this trade-off, maximizing the efficiency while ensuring the convergence rate matches the $0.5$ requirement.

\subsection{Unbounded Importance Weights}

\subsubsection{Hyperparameter Tuning for the Independent Importance Markov Chain}

This experiment explores the consequences of the choice of the hyperparameter $\eta$ on the rate of convergence of the IIMC as the sampling problem difficulty increases with dimension $d$. We directly model the $d$-dimensional case by taking importance weights that are products of $d$ i.i.d. marginals.
Consider a $d$-dimensional space where the target $\pi$ and proposal $q$ factorize into i.i.d.\ components as
\[\pi^{(d)}(x)=\prod_{i=1}^d\pi_0(x_i) \qquad \text{and} \qquad q^{(d)}(x) = \prod_{i=1}^d q_0(x_i).\]
Let $w_i=\pi_0(x_i)/q_0(x_i)$ for all $i\in\{1, \dots, d\}$, the importance weights write
\[w^{(d)}(x)=\frac{\pi^{(d)}(x)}{q^{(d)}(x)}=\prod_{i=1}^d w_i.\]
We model each marginal weight as $W_i\sim\Gamma(\alpha,\beta)$. Such weights can be obtained in practice, e.g. by taking $q_0(x)=\Gamma(x; \alpha, \beta)$ and $\pi_0(x)=x\Gamma(x; \alpha, \beta)$, where $\Gamma(\cdot\,; \alpha, \beta)x:\mapsto x^{\alpha-1}e^{-\beta x}\beta^{\alpha}/\Gamma(\alpha)$. To ensure the weights are valid, i.e. $\ME[W_i]=1$, we enforce $\alpha=\beta$. For all $t<1/\beta$, we have $\ME[e^{tW_i}]<\infty$, so the exponential moment condition of \Cref{thm:geometric-ergodicity} is satisfied for each marginal, and hence for the product weight $w^{(d)}$.

In this setting, since $r^\star=\infty$, all algorithms based on multiple tries fail to be geometrically ergodic as per \Cref{prop:limitations}. However, \Cref{thm:geometric-ergodicity} guarantees that the IIMC is still geometrically ergodic for any $\eta>0$.

In this Gamma scenario, the $\chi^2$-divergence between $\pi^{(d)}$ and $q^{(d)}$  is a natural measure of the problem's difficulty. Recall that for two densities $\pi$ and $q$, we define
\[\chi^2(\pi\|q)=\int\frac{\pi(x)^2}{q(x)}\d x - 1.\]
We can rewrite this as an expectation with respect to $q$: 
\[\chi^2(\pi\|q)=\ME_q[w^2]-1=\ME_q[w^2]-\ME_q[w]^2=\Var_q(w).\]
Thus the $\chi^2$-divergence equals the variance of the importance weights. For the marginal Gamma model with $\alpha=\beta$, we have $\chi^2(\pi_0\|q_0)=\Var(W_i)=1/\alpha$. For the full model, 
\[1+\chi^2(\pi^{(d)}\|q^{(d)})=\ME_{q^{(d)}}\!\left[(w^{(d)})^2\right]=\ME_{q_0}[w_0^2]^d =\bigl(1+\chi^2(\pi_0\|q_0)\bigr)^d.\]
Therefore, the $\chi^2$-divergence grows exponentially with $d$: increasing dimension directly corresponds to an increasingly difficult importance sampling problem.

\begin{figure}[h!]
  \caption{Geometric convergence rate of the IIMC as a function of dimension $d$ and scaling parameter $\eta$, for the product-of-Gammas weight model with per-coordinate variance $\nu=0.1$ (so $\ME[w]=1$ and $\Var(w)=(1+\nu)^d-1$). Estimated with $n=10^5$ Monte Carlo samples per cell. Darker shading indicates slower convergence; cyan contour lines mark rates $0.1$, $0.5$, $0.9$.}
  \label{fig:experiment-2}
  \includegraphics[width=\linewidth]{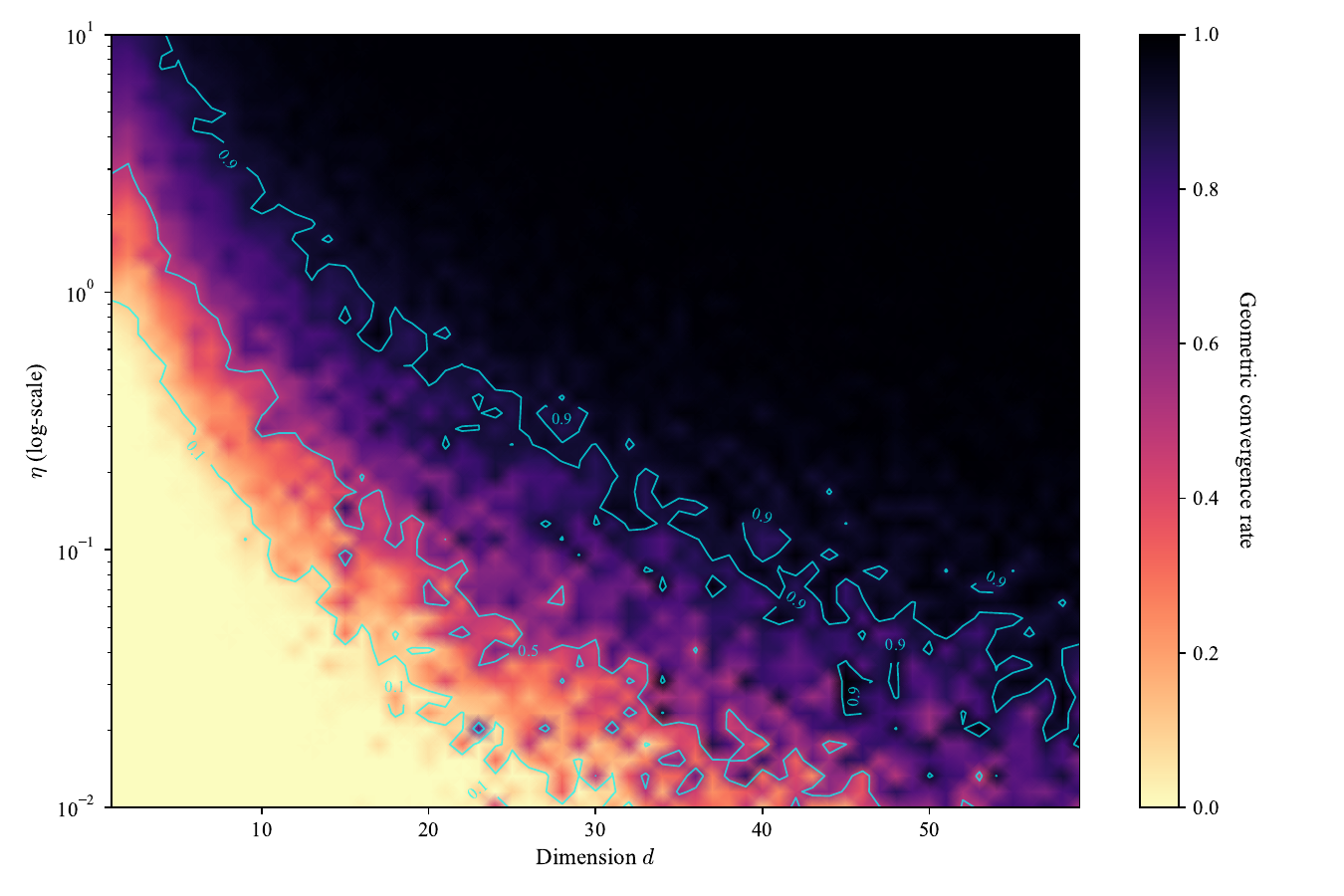}
\end{figure}

We set $\alpha=\beta=1/\nu$ with $\nu=0.1$, giving $\Var(W_i)=\nu=0.1$ per coordinate and $\chi^2(\pi_0 \| q_0)=0.1$. We then compute the geometric rate yielded by the IIMC for varying $\eta$ and dimensions $d\in\{1, \dots, 59\}$. The results are reported in \Cref{fig:experiment-2}.

\subsubsection{Comparison of the Kernels}

We repeat the bias-variance MSE decomposition of the previous section under the product-of-Gammas weight model introduced above. Since $r^\star=\infty$, by \Cref{prop:limitations}, every multiple-try kernel loses geometric ergodicity, while \Cref{thm:geometric-ergodicity} guarantees IIMC remains geometrically ergodic. Concretely, $q_0(x)=\Gamma(x;\alpha,\beta)$ and $\pi_0(x)=x\Gamma(x;\alpha,\beta)$ per coordinate, with $\alpha=\beta=10$ enforcing $\ME[W_i]=1$; the resulting marginal target is $\pi_0=\Gamma(\alpha+1,\beta)$. We take $d=10$ i.i.d. coordinates as before.

Chains are initialized at $x_0=1.8\cdot\mathbf1$: since $\ME_q[r]=1$ but $r(x_0)=1.8^{10}\approx357$, a typical fresh proposal is accepted away from $x_0$ with probability of order $1/357$ (this could be made arbitrarily worse by choice of $x_0$). Methods, budget-matching, and the grouped MSE estimator are as in the bounded experiment.

\begin{figure}[h!]
\caption{Bias-variance decomposition of the ergodic mean estimator under an unbounded weight $r(x)=\prod_i x_i$ ($d=10$, $\pi_i\sim\Gamma(11,10)$), against proposal budget $k=1/\eta$ at fixed total budget $B=4\,000$. Rows: test functions $h(x)=\max_i x_i$ and $h(x)=d^{-1}\sum_i\sin(x_i)$. Columns: squared bias, variance, MSE. Chains start at $x_0=1.8\cdot\mathbf1$, giving $r(x_0)\approx357$. We run $n=1\,000$ chains, split in $G=10$ groups. Error bars indicate $\pm1$ SEM. IIMC's bias remains lower across all $k$'s and both test functions, while its variance is strongest for the smooth test function but narrows toward parity with the multiple-try kernels at large $k$ for the tail-sensitive statistic.}
\includegraphics[width=\linewidth]{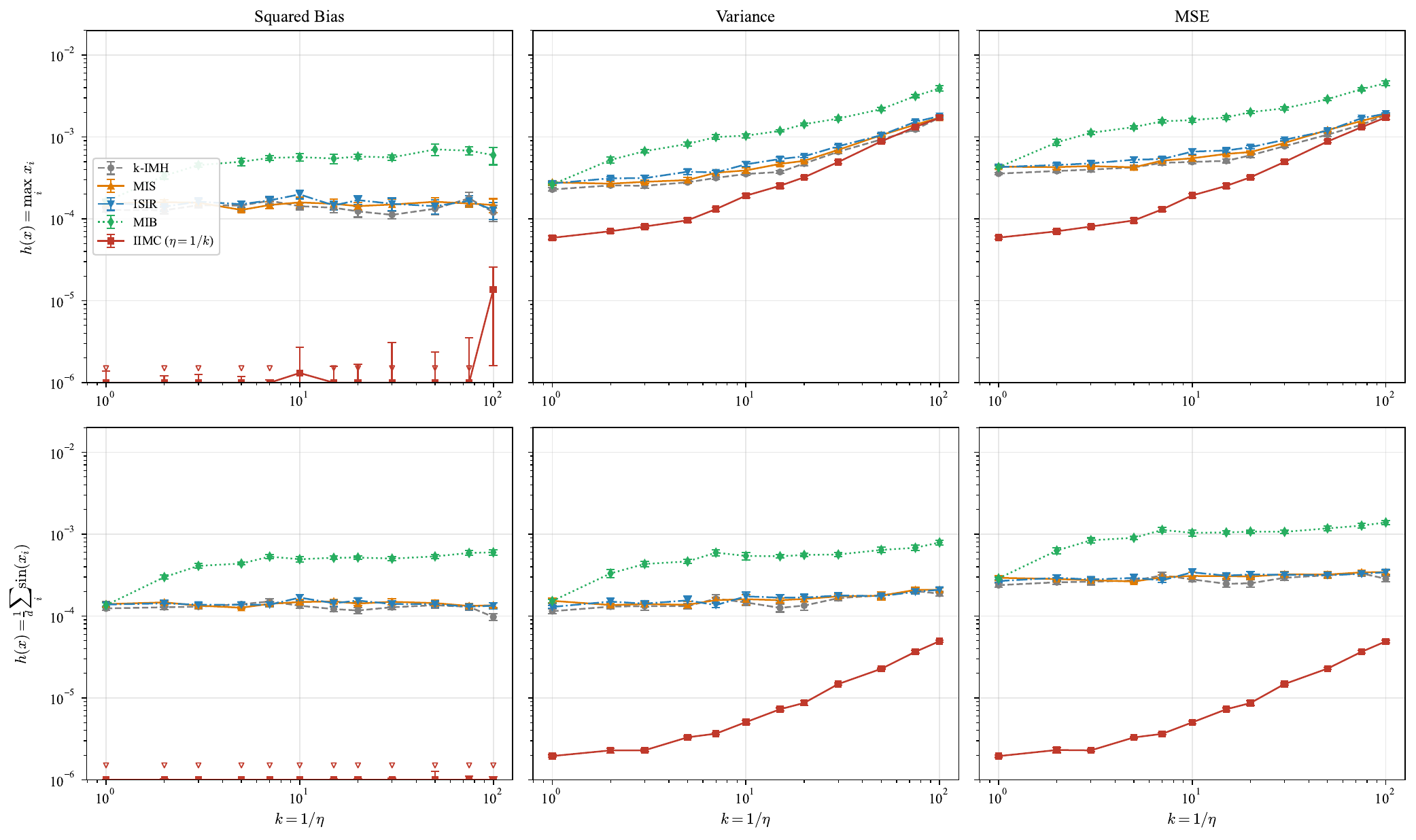}
\label{fig:mse-unbounded}
\end{figure}

\Cref{fig:mse-unbounded} shows IIMC's squared bias remains at the numerical noise floor across essentially the entire sweep for both test functions. The variance picture differs by test function: for the smooth statistic $h:x\mapsto d^{-1}\sum_i\sin(x_i)$, IIMC's variance stays one to two orders of magnitude below all four competitors across the full range of $k$. For the tail-sensitive statistic $h:x\mapsto \max_i x_i$, IIMC starts with the lowest variance at small $k$ but this advantage erodes as $k$ grows. This is due to the fixed budget, which gives IIMC's replication mechanism less room to translate into a variance advantage. MSE tracks variance closely here, since bias contributes comparatively little for any method on this problem, unlike the bounded case where bias and variance were of comparable magnitudes.

\newpage
\newpage

\begin{appendix}
\section{Expressions of the kernels}

\subsection{Multiple-Try Metropolis}\label{app:kernel-mtm}

Both Multiple-Try algorithms introduced in \Cref{sec:algorithm-mtm,sec:algorithm-MIS} are based on the general Multiple-Try Metropolis formulation by \cite{liu2000multiple}. Here, we start by deriving the kernel of the general Multiple-Try Metropolis algorithm. Applying the formula to the special case of the MIB algorithm will give \Cref{eq:mtm-kernel}.

In the general Multiple-Try Metropolis formulation, following \cite{liu2000multiple}, we use a state-dependent proposal $q(x, y)$ and define a generalized importance weight function:
\[r(y\sach x; \h) = \frac{\pi(y)}{q(x,y)}\,\h(x,y),\]
where $\h$ is a symmetric, non-negative function valued in $\R_+$. Given that for some $\ell\in\MN$, we are at $X_{\ell}=x$, the transition mechanism to $X_{\ell+1}$ is defined as follows.
\begin{enumerate}
    \item \textit{Proposals.} Draw $k$ independent samples from $q(x, \cdot)$ and let $(y_1, \dots, y_k)$ denote the outcome.
    \item \textit{Selection.} Select $J\in\{1, \dots, k\}$ with probabilities proportional to the weights $r(y_j\sach x; \h)$, for $j\in\{1, \dots, k\}$.
    \item \textit{Balancing Trials.} For $j\in\{1, \dots, k-1\}$, sample $y_j^*\sim q(y_J, \cdot)$. Set $y_k^*=x$.
    \item \textit{Acceptance.} Set $X_{\ell+1}=y_J$ with probability \begin{equation}\label{eq:ratio-mtm}
	\alpha_{\MTM}(x, y_{1:k}, y^*_{1:k}, J; \h) = \min\left\{1, \frac{\sum_{j=1}^k r(y_j\sach x; \h)}{\sum_{j=1}^k r(y_j^*\sach y_J; \h)} \right\}.
	\end{equation}
    Otherwise, set $X_{\ell+1}=x$.
\end{enumerate}
The so-called balancing trials $y_1^*, \dots, y_{k-1}^*$ add a significant computational overhead, but they are needed to ensure the detailed balance condition. 

\begin{proposition}
  The kernel $P_{\MTM}$ has the expression
  \[P_{\MTM}(x, \d y) = \gamma_{\MTM}(x)\delta_x(\d y) + \h(x, y) E_k(x, y) \pi(\d y),\]
where $\gamma_{\MTM}(x)=1-\int h(x, y)E_k(x, y)\pi(\d y)$.
\end{proposition}
\begin{proof}
  Let $x\in\sX$ and let $B \in \mX$ be a measurable set that does not contain $x$. In the algorithm above, the move to $y_J$ is accepted with probability $\alpha_{\MTM}(x, y_{1:k}, y^*_{1:k}, J; \h)$ given in \eqref{eq:ratio-mtm}, modeled by a random variable $U$ drawn uniformly on $[0, 1]$ and independently of all other sources of randomness. Since the candidate index $J$ can be any integer from $1$ to $k$, we sum over all (disjoint) possibilities: 
\[P_{\MTM}(x, B) = \sum_{j=1}^k \MP\left(\{y_j \in B\} \cap \{J=j\} \cap \{U\leq \alpha_{\MTM}(x, y_{1:k}, y^*_{1:k}, J; \h)\} \right).\]
To compute each of these probabilities, we integrate over the distributions of the proposals and the balancing trials. For notational ease, we let $S= \sum_{l=1}^k r(y_l\sach x; \h)$ be the total weight of the proposals, and $S_j^* = r(x\sach y_j; \h) + \sum_{m=1}^{k-1} r(y_m^*\sach y_j; \h)$ the total weight of the auxiliary set for the candidate $y_j$. We emphasize that the subscript $j$ in $S_j^*$ depends on the candidate which was selected. The kernel writes
\[P_{\MTM}(x, B) = \sum_{j=1}^k \iint \one_B(y_j) \frac{r(y_j\sach x; \h)}{S} \min\!\left(1, \frac{S}{S_j^*}\right) \left(\prod_{l=1}^k q(x, \d y_l)\right) \left(\prod_{m=1}^{k-1} q(y_j, \d y_m^*)\right).\]
By substituting the expression $r(y_j\sach x; \h)=\pi(y_j)\h(x,y_j)/q(x,y_j)$, we can isolate the integral over $y_j \in B$ and obtain 
\[P_{\MTM}(x, B) = \sum_{j=1}^k \int_B \pi(\d y_j)\h(x, y_j) \left[ \iint \min\!\left(\frac{1}{S}, \frac{1}{S_j^*}\right) \left(\prod_{l \neq j} q(x, \d y_l)\right)\left(\prod_{m=1}^{k-1} q(y_j, \d y_m^*)\right)\right].\]
Since the proposals are independent, the inner double integral is an expectation. Specifically, for all $y\in\sX$, if we let
\begin{equation*}
  E_k(x, y) = k \,\ME\!\left[\min\left(\frac{1}{r(y\sach x; \h) + \sum_{l=1}^{k-1} r(y_l\sach x; \h)}, \frac{1}{r(x\sach y; \h) + \sum_{m=1}^{k-1} r(y_l^*\sach y; \h)} \right) \right],
\end{equation*}
then by symmetry (all the terms are equal because the proposals are i.i.d.) we have
\begin{equation*}
  P_{\MTM}(x, B) = \frac{1}{k}\sum_{j=1}^k\int_B  \h(x, y) E_k(x, y) \pi(\d y)=\int_B \h(x, y) E_k(x, y) \pi(\d y).
\end{equation*}
Finally, the MTM kernel writes
\[P_{\MTM}(x, \d y) = \gamma_{\MTM}(x)\delta_x(\d y) + \h(x, y) E_k(x, y) \pi(\d y),\]
where $\gamma_{\MTM}(x)=1-\int h(x, y)E_k(x, y)\pi(\d y)$.
\end{proof}

Consider now the MIB kernel, $P_{\MIB}$, obtained by taking $q(x, y)=q(y)$ and $h\equiv 1$ in the derivation above. It writes
\[P_{\MIB}(x, \d y)=\gamma_{\MIB}(x)\delta_x(\d y) + E_k(x, y) \pi(\d y),\]
where 
\begin{equation*}
  E_k(x, y) = k \,\ME\!\left[\min\left(\frac{1}{r(y) + \sum_{l=1}^{k-1} r(y_l)}, \frac{1}{r(x) + \sum_{m=1}^{k-1} r(y^*_m)}\right)\right].
\end{equation*}
\begin{proposition}\label{prop:posit-mib}
  The kernel $P_{\MIB}$ is positive.
\end{proposition}
\begin{proof}
  We must show that for any square-integrable function $f$, we have $\langle f, E_k f \rangle\geq0$. We use the identity for non-negative numbers $a$ and $b$: $\min(a, b)=\int_0^\infty \one\{a \geq u\}\one\{b \geq u\}\d u$. Let $Y_1, \dots, Y_{k-1}, Y_1^*, \dots, Y_{k-1}^*$ denote the random variables corresponding to the candidate draws and balancing trials. For notational ease, let $S=\sum_{l=1}^{k-1} r(Y_l)$ and $S^*=\sum_{m=1}^{k-1} r(Y^*_m)$. The notation $\ME_{S, S^*}$ means that the expectation is taken with respect to the random variables $S$ and $S^*$. With $a=(r(y) + S)^{-1}$ and $b=(r(x) + S^*)^{-1}$, we get
  \[E_k(x, y) = k \, \ME_{S, S^*}\!\left[\int_0^\infty \one\left\{\frac{1}{r(y) + S} \geq u\right\} \one\left\{\frac{1}{r(x) + S^*} \geq u\right\} \d u \right]\]
  Since the integrands are non-negative, Tonelli's Theorem yields
  \[E_k(x, y)=k \int_0^\infty \ME_{S, S^*}\!\left[ \one\left\{\frac{1}{r(y) + S} \geq u\right\} \one\left\{\frac{1}{r(x) + S^*} \geq u\right\} \right] \d u.\]
  By independency of $S$ and $S^*$, we have
  \[E_k(x, y)=k \int_0^\infty \ME_S\!\left[\one\left\{\frac{1}{r(y) + S} \geq u\right\} \right] \ME_{S^*}\!\left[ \one\left\{\frac{1}{r(x) + S^*} \geq u\right\} \right] \d u.\]
  Define the function $g_u:z\mapsto=\ME_S[\one\{(r(z) + S)^{-1}\geq u\}]$, so that 
  \[E_k(x, y) = k\int_0^\infty g_u(y) g_u(x) \d u.\]
  Let $f\in L^2(\pi)$, and compute $\langle f, E_k f\rangle_{\pi}$. The integral expression is 
  \begin{align*}
    \iint f(x) E_k(x, y) f(y) \pi(\d x) \pi(\d y) &= k \int_0^\infty \left( \int f(x) g_u(x) \pi(\d x) \right) \left( \int f(y) g_u(y) \pi(\d y) \right) \d u \\
    &= k \int_0^\infty \left( \int f(x) g_u(x) \pi(\d x) \right)^2 \d u.
  \end{align*}
  We conclude that $\langle f, E_k f\rangle_{\pi}\geq 0$, hence the kernel is positive.
\end{proof}

\subsection{Multiple-Try Metropolis with Independent Sampling}\label{app:kernel-MIS}

Recall the setting of the MIS algorithm from \Cref{sec:algorithm-MIS}.

\begin{proposition}
  The kernel $P_{\MTMIS}$ has the expression
  \begin{equation*}
  P_{\MTMIS}(x, \d y)=\gamma_{\MTMIS}(x)\delta_x(\d y) + H_k(\max\{r(x), r(y)\})\,\pi(\d y),
\end{equation*}
where $\gamma_{\MTMIS}=1-\int H_k(\max\{r(x), r(y)\})\pi(\d y)$.
\end{proposition}
\begin{proof}
  Let $x\in\sX$ and $B \in \mX$ be such that $x \notin B$. The probability $P_{\MTMIS}(x, B)$ of the chain moving to a state in $B$ from $x$ is the probability that a candidate in $B$ is proposed, selected, and accepted. Due to the symmetry of the $k$ independent trials, assuming that $U$ is a random variable uniformly distributed on $[0, 1]$ and independent of all other sources of randomness, this probability writes
\[P_{\MTMIS}(x, B) = k \, \MP(\{y_k \in B\}\cap\{J=k\}\cap\{U\leq\alpha_{\MTMIS}(x, y_{1:k}, J)\}).\]
This probability can be written explicitly by integrating over the joint proposal distribution. Let $y = y_k$. The event $\{J=k\}$ implies selecting $y$ with probability $r(y) / (r(y) + \sum_{j=1}^{k-1} r(y_j))$. By rewriting the acceptance ratio as $\left[r(y) + \sum_{j=1}^{k-1} r(y_j)\right] / \left[r(x) + \sum_{j=1}^{k-1} r(y_j)\right]$, we get
\[P_{\MTMIS}(x, B) = k \iint\one_B(y) \, \frac{r(y)}{r(y) + \sum_{j=1}^{k-1} r(y_j)} \, \min\!\left( 1, \frac{r(y) + \sum_{j=1}^{k-1} r(y_j)}{r(x) + \sum_{j=1}^{k-1} r(y_j)} \right) \left(\prod_{j=1}^{k-1} q(\d y_j)\right) q(\d y).\]
This yields $P_{\MTMIS}(x, B) = \int_B H_k(\max\{r(x), r(y)\})\,\pi(\d y)$, 
where $H_k$ is defined as in \eqref{eq:hk-def}, i.e.,
\begin{equation*}
  H_k(z)=k\int \frac{1}{z+\sum_{j=1}^{k-1}r(y_j)}\left(\prod_{j=1}^{k-1}q(\d y_j)\right).
\end{equation*}
An interesting alternative expression is
\begin{equation*}
  P_{\MTMIS}(x, B) = \int_B \min\{H_k(r(x)), H_k(r(y))\}\,\pi(\d y).
\end{equation*}
Finally, the MIS kernel can be decomposed as
\begin{equation*}
  P_{\MTMIS}(x, \d y)=\gamma_{\MTMIS}(x)\delta_x(\d y) + H_k(\max\{r(x), r(y)\})\,\pi(\d y),
\end{equation*}
where $\gamma_{\MTMIS}=1-\int H_k(\max\{r(x), r(y)\})\pi(\d y)$.
\end{proof}

\begin{proposition}
  The kernel $P_{\MTMIS}$ is positive.
\end{proposition}
\begin{proof}
  Similar to the proof of \Cref{prop:posit-mib}, we use the integral representation for the minimum:
\[\min\{H_k(r(x)), H_k(r(y))\}=\int_0^\infty \one\{H_k(r(x)) \geq u\} \, \one\{H_k(r(y)) \geq u\}\, \d u.\]
Defining the indicator function $g_u(z)=\one\{H_k(r(z)) \geq u\}$, and letting $K$ denote the integral operator associated with the transition kernel $H_k(\max\{r(x), r(y)\})$, we deduce that for any function $f\in L^2(\pi)$,
\[\langle f, Kf \rangle_\pi = \int_0^\infty \left( \int f(x) g_u(x) \pi(x)\,\d x \right)^2 \d u\geq 0.\]
Hence, the kernel $P_{\MTMIS}$ is positive.
\end{proof}

\subsection{Iterated Sampling Importance Resampling}\label{app:kernel-isir}

We place ourselves in the context of \Cref{sec:algorithm-isir}.
\begin{proposition}
  The kernel $P_{\ISIR}$ has the expression
  \[P_{\ISIR}(x, \d y) = \gamma_{\ISIR}(x)\delta_x(\d y) + H_k(r(x)+r(y))\pi(\d y),\]
where $\gamma_{\ISIR}(x) = 1 - \int H_k(r(x)+r(y))\pi(\d y)$.
\end{proposition}
\begin{proof}
  Let $x \in \sX$ and $B \in \mX$ with $x \notin B$. The probability of moving to a set $B$ is the probability that one of the proposals $y_1, \dots, y_k$ lies in $B$ and is selected. Since $x \notin B$, the selection of $y_0=x$ does not contribute to the transition, because in this case selecting the index $J=0$ means the chain stays at $x$ and does not move to $B$. Therefore, we have
\[P_{\ISIR}(x, B) = \sum_{j=1}^{k} \MP(\{y_j \in B\}\cap\{J=j\}).\]
Conditioned on the set of proposals, the probability of selecting index $j$ is $r(y_j) / \sum_{j=0}^{k} r(y_l)$, with $y_0=x$. By symmetry, all the terms in the sum are identical. Thus,
\[P_{\ISIR}(x, B) = k \int_{B} \left[ \int \frac{r(y_1)}{r(x) + r(y_1) + \sum_{j=2}^{k} r(y_j)} \prod_{j=2}^{k} q(\d y_j) \right] q(\d y_1).\]
Using the notation $H_k$ introduced in \eqref{eq:hk-def}, we obtain
\[P_{\ISIR}(x, B) = \int_{B} H_k(r(x)+r(y)) \pi(\d y).\]
Finally, the ISIR kernel writes
\[P_{\ISIR}(x, \d y) = \gamma_{\ISIR}(x)\delta_x(\d y) + H_k(r(x)+r(y))\pi(\d y),\]
where $\gamma_{\ISIR}(x) = 1 - \int H_k(r(x)+r(y))\pi(\d y)$.
\end{proof}

\begin{proposition}
  The ISIR kernel, $P_{\ISIR}$, is positive.
\end{proposition}
This property was already established in \cite[Theorem 1]{andrieu2018uniform} with a different approach. We provide here a direct, self-contained proof. 
\begin{proof}
  We proceed in a similar fashion as in the proof of \Cref{prop:posit-mib}, focusing on the transition part $H_k(r(x) + r(y))$. We write $H_k(z)=k\ME[1/(z+S)]$, where $S=\sum_{j=1}^{k-1}r(Y_j)$, with $Y_1, \dots, Y_{k-1}$ drawn independently from $q$.  Using the integral representation $1/u = \int_0^\infty e^{-tu} \d t$, we obtain
\[\ME\!\left[\frac{1}{r(x) + r(y) + S}\right] = \int_0^\infty \ME\!\left[e^{-t(r(x) + r(y) + S)}\right] \d t.\]
By the independence of the proposals, we deduce the factorization
\[H_k(r(x)+r(y))=k\int_0^\infty\exp(-t r(x))\exp(-t r(y)) \ME[\exp(-tS)]\d t.\]
Therefore, with the notation $\mu(t)=\ME[\exp(-tS)]$, and letting $K$ denote the integral operator associated with the transition kernel $H_k(r(x)+r(y))$, for any $f \in L^2(\pi)$ we have:
\[\langle f, Kf \rangle_\pi =k \int_0^\infty \mu(t)\left(\int f(x) \exp(-t r(x)) \pi(\d x)\right)^2\d t \geq 0.\]
This concludes the proof.
\end{proof}

\subsection{Independent Importance Markov Chain}\label{app:iimc}

We derive the expression of the kernel when starting from a state in the atom set $\uA=\sX\times\{0\}$.

Recall that from the IIMC algorithm in \Cref{sec:algorithm-imc}, when the chain is at $(X_{\ell}, M_{\ell})=(x, 0)$, it enters the renewal loop. 
It repeatedly draws a candidate $y\sim q(\cdot)$ and a replica count $K\sim R(y, \cdot)$ until $K\geq 1$. Once a valid $K$ is drawn, the next state is $(X_{\ell+1}, M_{\ell+1})=(y, K-1)$. 

Let $p_0$ be the probability that a single proposal loop results in a rejection (i.e., drawing $K=0$). It writes
\begin{equation}\label{eq:p0}
  p_0=\int R(y', 0) \, q(\d y').
\end{equation}
To move to the state $(y, m)\in\sX\times\MN^*$ from $(x, 0)\in\uA$ after $i$ draws in the renewal loop, we must reject the proposal $i-1$ times and draw $K=m+1$ on the $i$-th attempt. Therefore, 
\[
  P_{\IIMC}((x, 0), \d y\times\{m\}) = \sum_{i=1}^{\infty}\left(p_0^{i-1} R(y, m+1)\, q(\d y)\right) = \left(\sum_{i=1}^{\infty}p_0^{i-1}\right)R(y, m+1)\, q(\d y).\]
Since $\pi(\setdef{x\in\sX}{q(x)=0})=0$ by assumption (so the importance ratio $r$ is well-defined $\pi$-almost everywhere), we have $p_0<1$ and the rightmost series evaluates to $1/(1-p_0)$. Plugging the expression \eqref{eq:p0} in the previous equation yields
\[P_{\IIMC}((x, 0), \d y\times\{m\})=\frac{R(y, m+1) \, q(\d y)}{1-\int R(y', 0) \, q(\d y')}.\]

\end{appendix}

\bibliographystyle{unsrtnat}
\bibliography{references.bib}

\end{document}

%% file: macros.tex
\renewcommand{\d}{\mathrm{d}}

\newcommand{\Sp}{\mathrm{sp}}
\newcommand{\abs}{\mathrm{abs}}

\newcommand{\one}{\mathds{1}}

\newcommand{\mN}{\mathcal{N}}

\newcommand{\mP}{\mathcal{P}}

\newcommand{\mX}{\mathcal{X}}

\newcommand{\sX}{\mathsf{X}}

\newcommand{\MC}{\mathbb{C}}

\newcommand{\ME}{\mathbb{E}}

\newcommand{\MM}{\mathbb{M}}
\newcommand{\MN}{\mathbb{N}}

\newcommand{\MP}{\mathbb{P}}

\newcommand{\R}{\mathbb{R}}

\newcommand{\Var}{\mathrm{Var}}

\newcommand{\vertiii}[1]{{\left\vert\kern-0.25ex\left\vert\kern-0.25ex\left\vert #1
            \right\vert\kern-0.25ex\right\vert\kern-0.25ex\right\vert}}

\newcommand{\sach}{\,|\,}

\newcommand{\Id}{\mathbf{I}}

\newcommand{\Gap}{\mathrm{gap}}
\newcommand{\TV}{\mathrm{TV}}

\newcommand{\setdef}[2]{\left\{#1~:~#2\right\}}

\newcommand{\tpi}{\tilde\pi}
\newcommand{\ISIR}{\mathrm{ISIR}}
\newcommand{\MTM}{\mathrm{MTM}}
\newcommand{\MIB}{\mathrm{MIB}}
\newcommand{\MTMIS}{\mathrm{MIS}}
\newcommand{\IMH}{\mathrm{IMH}}
\newcommand{\IIMC}{\mathrm{IIMC}}
\newcommand{\uA}{\mathrm{A}}
\newcommand{\bC}{\bm{\mathrm{C}}}

\newcommand{\h}{h}

\newcommand\restr[2]{{
            \left.\kern-\nulldelimiterspace 
            #1 
            \vphantom{\big|} 
            \right|_{#2} 
        }}

\newcommand{\tnormsymb}{\lvert\kern-0.25ex\lvert\kern-0.25ex\lvert}
\DeclarePairedDelimiter{\triplenorm}{\tnormsymb}{\tnormsymb}

\DeclareMathOperator*{\piesssup}{\pi-ess\,sup}
\DeclareMathOperator*{\piessinf}{\pi-ess\,inf}